\documentclass[letterpaper,journal]{IEEEtran}
\usepackage[T1]{fontenc}
\usepackage[utf8]{inputenc}
\usepackage{amsmath,amsfonts,amssymb}
\usepackage{cases}
\usepackage{bm}
\usepackage{array,booktabs}
\usepackage{mathrsfs}
\usepackage{graphicx}
\usepackage[dvipsnames]{xcolor}
\usepackage{tikz}
\usetikzlibrary{arrows.meta,positioning,tikzmark,calc}
\definecolor{lamtLone}{RGB}{250,235,233}
\definecolor{lamtLtwo}{RGB}{252,247,224}
\definecolor{lamtLthree}{RGB}{234,242,250}
\definecolor{lamtLoneAccent}{RGB}{156,53,57}
\definecolor{lamtLtwoAccent}{RGB}{137,96,16}
\definecolor{lamtLthreeAccent}{RGB}{38,92,145}
\newcounter{lamtalgrow}
\newcommand{\lamtalgbackgrounds}{}
\newcommand{\lamtalgbadges}{}
\newcommand{\lamtalgpaint}[5]{%
  \iftikzmarkoncurrentpage{#1}%
    \fill[#2] ([yshift=#4]pic cs:#1)
      rectangle ([xshift=#3,yshift=-#5]pic cs:#1);
    \coordinate (#1-top) at ([xshift=#3,yshift=#4]pic cs:#1);
    \coordinate (#1-bottom) at ([xshift=#3,yshift=-#5]pic cs:#1);
  \fi}
\newcommand{\lamtalgfont}{\normalfont\fontsize{7}{8}\selectfont}
\newcommand{\lamtalgregionpaint}[4]{%
  \iftikzmarkoncurrentpage{#1}%
      \node[font=\lamtalgfont,text=#3,
        inner xsep=2pt,inner ysep=.5pt,xshift=-10pt]
        at ($(#1-top)!.5!(#2-bottom)$) {#4};
  \fi}
\newcommand{\lamtalgregionstart}[2]{%
  \edef\lamtalgfirstmark{lamt-row-\number\numexpr\value{lamtalgrow}+1\relax}%
  \def\lamtalgregioncolor{#1}\def\lamtalgregiontext{#2}}
\newcommand{\lamtalgregionend}{%
  \xdef\lamtalgbadges{\unexpanded\expandafter{\lamtalgbadges}%
    \noexpand\lamtalgregionpaint{\lamtalgfirstmark}{lamt-row-\arabic{lamtalgrow}}%
      {\lamtalgregioncolor}{\lamtalgregiontext}}}
\AddToHook{shipout/background}{%
  \begin{tikzpicture}[remember picture,overlay]
    \lamtalgbackgrounds
    \lamtalgbadges
  \end{tikzpicture}}
\usepackage{algorithm,algorithmic}
\newlength{\lamtalgwidth}
\newsavebox{\lamtalgrowbox}
\newcommand{\lamtalgshade}[2]{\begingroup%
\sbox{\lamtalgrowbox}{\hspace*{\dimexpr\lamtalgwidth-\linewidth\relax}%
\parbox[t]{\dimexpr\linewidth-21pt\relax}{\raggedright#2}\hspace*{20pt}}%
\hspace*{\dimexpr\linewidth-\lamtalgwidth\relax}%
\stepcounter{lamtalgrow}%
\edef\lamtalgmark{lamt-row-\arabic{lamtalgrow}}%
\expandafter\tikzmark\expandafter{\lamtalgmark}%
\xdef\lamtalgbackgrounds{\unexpanded\expandafter{\lamtalgbackgrounds}%
\noexpand\lamtalgpaint{\lamtalgmark}{#1}{\the\wd\lamtalgrowbox}%
{\the\dimexpr\ht\lamtalgrowbox+1.5pt\relax}%
{\the\dimexpr\dp\lamtalgrowbox+1.5pt\relax}}%
\usebox{\lamtalgrowbox}\endgroup\par}

\usepackage{textcomp,stfloats,url,verbatim}
\usepackage{cite,balance}
\usepackage{amsthm}
\usepackage[colorlinks=true,citecolor=blue,linkcolor=blue,urlcolor=blue]{hyperref}
\allowdisplaybreaks
\newtheorem{ppn}{Proposition}
\newtheorem{lemma}{Lemma}

\newtheorem{remark}{Remark}
\theoremstyle{definition}

\newcommand{\ppnref}[1]{\textbf{Proposition~\ref{#1}}}
\newcommand{\lmref}[1]{\textbf{Lemma~\ref{#1}}}
\newcommand{\algref}[1]{\textbf{Algorithm~\ref{#1}}}

\newcommand{\figref}[1]{Fig.~\ref{#1}}

\DeclareMathOperator{\diag}{diag}

\DeclareMathOperator{\rank}{rank}
\DeclareMathOperator{\range}{range}

\newcommand{\E}{\mathbb E}
\newcommand{\CN}{\mathcal{CN}}

\begin{document}

% 中文：LaMT：面向千波束低轨卫星通信的分层多波束传输。
\title{LaMT: Layered Multibeam Transmission for Thousand-Beam LEO Satellite Communications}
% 七位合作者的姓名、会员标注及联系方式见 TCOM 10.1109/TCOMM.2026.3742849 首页。
\author{Yafei Wang, Wenjin Wang, \textit{Member, IEEE}, Yiming Zhu, Vu Nguyen Ha, \textit{Senior Member, IEEE},\\
Zhen Gao, \textit{Senior Member, IEEE}, Zhili Sun, \textit{Senior Member, IEEE}, Xiaofan Xu, Rui Ding,\\
Symeon Chatzinotas, \textit{Fellow, IEEE}, and Bj\"orn Ottersten, \textit{Fellow, IEEE}%
\thanks{Yafei Wang, Wenjin Wang, and Yiming Zhu are with the National Mobile Communications Research Laboratory, Southeast University, Nanjing 210096, China, and also with Purple Mountain Laboratories, Nanjing 211100, China (e-mail: \{wangyf, wangwj, ymzhu\}@seu.edu.cn).}%
% 高镇的单位、邮箱和会员标注见 ReFLEX, arXiv:2606.00263，第1页。
\thanks{Zhen Gao is with the School of Interdisciplinary Science, Beijing Institute of Technology, Beijing 100081, China (e-mail: gaozhen16@bit.edu.cn).}%
% 来源：10.1109/TCOMM.2026.3742964，研究所名称依萨里大学官网。
\thanks{Zhili Sun is with the 5G/6G Innovation Centre, Institute for Communication Systems, University of Surrey, Guildford GU2 7XH, U.K. (e-mail: z.sun@surrey.ac.uk).}%
% 三家上海单位及邮编见 Sensors 10.3390/s26103230；arXiv:2609.08556 首页亦列 201210。
\thanks{Xiaofan Xu is with Shanghai Satellite Network Research Institute Co., Ltd., Shanghai Key Laboratory of Satellite Network, and State Key Laboratory of Satellite Network, all in Shanghai 201210, China (e-mail: \mbox{xiaofanxu@sina.com}).}%
\thanks{Rui Ding is with China Satellite Network Group Company Ltd., Beijing 100029, China (e-mail: greatdn@qq.com).}%
% 地址来源：Multi-LEO Satellite Cooperative Transmission: A Spatial-Temporal-Frequency Perspective，第1页署名脚注；Vu Nguyen Ha的姓名、会员身份、单位与邮箱及其余邮箱沿用历史TCOM、JSAC论文。
\thanks{Vu Nguyen Ha, Symeon Chatzinotas, and Bj\"orn Ottersten are with the Interdisciplinary Centre for Security, Reliability and Trust (SnT), University of Luxembourg, L-1855 Luxembourg, Luxembourg (e-mail: \{vu-nguyen.ha, symeon.chatzinotas, bjorn.ottersten\}@uni.lu).}%
% 待确认：本文通讯作者及资助信息；不直接沿用历史论文中的角色、项目或投稿日期。
}
\IEEEaftertitletext{\vspace{-3mm}}
\maketitle
\begin{abstract}
% 中文：随着全球宽带接入需求持续增长，低轨卫星通信正向并发千波束低轨卫星（TBLEO）系统演进，其传输规模的扩大亟需高性能低复杂度的传输架构支撑。
% 为此，本文提出分层多波束传输（LaMT）架构，通过码本波束成形（L1）、稀疏波位合成（L2）与分组预编码（L3）三级处理，结合多时间尺度更新。该架构通过稀疏处理、各层的高效执行以及多时间尺度权值更新，降低千波束并发传输的计算开销。
% 对于空间设计，我们推导不同L2波位合成设计下LaMT与阵元域预编码之间的统一期望和频谱效率差及其界，并设计用户分组与波位波束选择方法，提出低复杂度静态LaMT算法。
% 对于时间设计，我们将L2跟踪后重算与复用联合ZF权值的期望和频谱效率差分解为有用信号增益变化和残余用户间干扰的贡献，并构建动态LaMT算法，在两次L3重算之间跟踪波位并可对复用权值进行一阶响应修正。
% 该架构还允许在射频端实现L1，同时保留数字基带对波束指向和干扰抑制的控制能力。
% 仿真表明，在代表性设置下，静态LaMT以阵元域预编码基线2.84%的逐符号等效复乘次数达到其92.6%的平均和频谱效率；动态LaMT仅用周期性重算的阵元域ZF基线0.253%的累计更新时间，即可达到其92.0%的平均和频谱效率。
Driven by growing demand for global broadband access, satellite communications are evolving toward thousand-beam low Earth orbit (TBLEO) systems, whose increasing transmission scale calls for high-performance, low-complexity transmission architectures. To this end, we propose layered multibeam transmission (LaMT), which combines codebook-based beamforming (L1), sparse position-beam synthesis (L2), and groupwise precoding (L3) with multi-timescale updates. 
{This architecture reduces the computational cost of thousand-beam concurrent transmission through sparse processing, efficient execution of its layers, and multi-timescale weight updates.}
For spatial design, we {derive a unified expression and bounds for the difference in expected sum spectral efficiency (SE) between} LaMT with different L2 synthesis designs and antenna-domain precoding. 
We develop methods for kernel-weighted sparse beam synthesis and user grouping that form the basis of the static LaMT algorithm. 
For temporal design, we {decompose the difference in expected sum SE} between recomputing and reusing L3 weights for the same tracked L2.
This reveals how mismatch between beams and reused L3 affects desired signal gain and interference suppression. We develop a response correction method for reused L3 and incorporate it into the dynamic LaMT algorithm.
{The architecture also allows L1 to be implemented at radio frequency while retaining digital control over beam steering and interference suppression.}
In representative simulations, static LaMT achieves 92.6\% of the average {sum SE} of antenna-domain precoding with only 2.84\% of its per-symbol equivalent complex multiplications. Dynamic LaMT achieves 92.0\% of the average {sum SE} of antenna-domain precoding with periodic recomputation, using only 0.253\% of its cumulative update time.
\end{abstract}
\vspace{-4mm}
% 中文：引言。
\vspace{-2mm}
\section{Introduction}\label{sec:introduction}
\vspace{-1mm}

% 中文：卫星通信通过向地面基础设施难以覆盖的区域提供无线接入，成为下一代移动网络的重要组成部分。多波束卫星可将波束独立指向业务需求较高的区域，并在地理上分散的区域间复用频谱。不断增长的宽带需求推动低轨多波束系统向千波束低轨卫星（TBLEO）系统演进，以同时服务更多此类区域。ITU-R M.2514 报告将支持多达一千个波束、面向移动或地固小区的连续波束指向以及在轨重构列为灵活卫星载荷的能力。中轨 O3b mPOWER 星座支持单星形成数千个波束。在低轨，Starlink 单星支持的下行波束数已从 V2 的 192 个增至 V3 的 2,048 个。AST SpaceMobile 的低轨卫星在设计上可同时运行数千个电控波束，并在卫星运动时跟踪地固小区。对于利用用户信道状态信息（CSI）进行多用户传输的 TBLEO 系统，在跟踪数千个波束的同时抑制随卫星运动而变化的同频干扰，给有限的星上计算资源带来了沉重负担。
Satellite communication is becoming an important component of next-generation mobile networks by providing wireless access beyond the reach of terrestrial infrastructure~\cite{Cao2025Interference}. 
{Multibeam satellites can independently steer beams toward areas of high traffic demand and reuse spectrum across geographically separated areas~\cite{Wang2025MobileInternet}. Growing broadband demand drives multibeam systems in low Earth orbit (LEO) toward thousand-beam LEO (TBLEO) operation to serve more of these areas simultaneously.}
{ITU-R Report M.2514 lists support for up to 1,000 beams, continuous beam steering for moving or Earth-fixed cells, and in-orbit reconfiguration among the capabilities of flexible satellite payloads~\cite{ITUR2022M2514}. The O3b mPOWER constellation in medium Earth orbit supports thousands of beams per satellite~\cite{SES2020O3bmPOWER}. In low Earth orbit, the number of downlink beams supported per Starlink satellite has increased from 192 in V2 to 2,048 in V3~\cite{StarlinkV3Satellites}. AST SpaceMobile's LEO satellites are designed to operate thousands of electronically steerable beams simultaneously and to track Earth-fixed cells as the satellites move~\cite{Yao2025ASTSpaceMobile}.}
{In TBLEO systems that exploit channel state information (CSI) for multiuser transmission~\cite{You2020LEO}, tracking thousands of beams while suppressing cochannel interference that varies with satellite motion places substantial demands on limited onboard processing resources~\cite{Lin2026SatelliteIntelligence}.}

% 中文：多用户预编码通过联合设计发射权值管理用户间干扰，相关方法包括兼顾方向图保持的干扰抑制、加权均方误差优化和学习型设计。星地传播时延与卫星运动使准确瞬时CSI的获取面临困难。为应对这一困难，发射端可以根据上行探测测量外推出下行 CSI，也可以利用变化较慢的统计 CSI（sCSI），如用户方向和平均信道增益，设计预编码器。在低轨大规模多输入多输出（MIMO）系统中，sCSI 已用于预编码、用户分组以及低复杂度用户调度。文献 Li2022Downlink 对遍历和频谱效率的优化进一步确立了其模型下的单流传输最优性，并得到简化的预编码设计。基于 sCSI 的传输设计还进一步被拓展至多星协作。尽管 sCSI 降低了信道估计与反馈开销，权值生成和逐符号处理的计算成本仍随系统规模增长。
{Multiuser precoding manages interuser interference through joint transmit weight design~\cite{Wagner2012RZF}, with approaches including interference suppression with radiation-pattern preservation~\cite{Angeletti2026Resilient}, weighted mean-square-error optimization~\cite{Wang2026Stochastic}, and learning-based design~\cite{Wang2025Tensor}.} Satellite-ground propagation delays and satellite motion hinder accurate {instantaneous CSI} acquisition. {To address this difficulty, the transmitter can extrapolate downlink CSI from uplink sounding measurements~\cite{Meshram2026Extrapolation} or design its precoder using more slowly varying statistical CSI (sCSI), such as user directions and average channel gains.} In LEO massive multiple-input multiple-output (MIMO) systems, sCSI supports precoding and user grouping~\cite{You2020LEO}, as well as low-complexity user scheduling~\cite{Wu2023Scheduling}. {Optimization of ergodic sum spectral efficiency (SE)} in~\cite{Li2022Downlink} further established single-stream optimality under the considered model and yielded simplified precoding designs. Transmission designs based on sCSI have been further extended to multi-satellite cooperation~\cite{Wang2026Perspective,Zhu2026Synchronization,Wang2026Semantic}. Although sCSI reduces channel acquisition overhead~\cite{You2020LEO,Li2022Downlink}, weight generation and per-symbol processing remain increasingly costly as system dimensions grow.

% 中文：大规模阵列与高并发传输推动了低复杂度预编码架构的研究。混合模拟数字预编码~\cite{You2022Hybrid}与近期兴起的微波线性模拟计算机（MiLAC）~\cite{Wang2026MiLAC}分别通过模拟波束成形和可调微波网络减少射频（RF）链需求。然而，在线性预编码下，独立空间数据流的数量受射频链数限制，因此，支持千流并发仍需在卫星载荷的质量预算内配置大量射频链。
% 中文：在信号处理层面，联合空分与复用根据信道协方差设计预波束成形矩阵，再基于降维后的等效信道进行多用户预编码~\cite{Adhikary2013JSDM}。
% 中文：多层预编码将小区间干扰抑制、有用信号波束成形和小区内多用户预编码分别交由不同层处理，各层可按不同时间尺度更新~\cite{Alkhateeb2017MultiLayer}。
% 中文：波束空间传输先在选定波束上对用户数据进行预编码，再映射至阵元域发送，从而降低预编码的处理维数，基于固定空间基的虚拟信道表示~\cite{Sayeed2002Virtual}为此提供了基础。具体而言，逐用户稀疏波束空间预编码为各用户选择少量DFT波束~\cite{Gonultas2021Hardware}，波束结构预编码则从采样导向矢量字典中选择并组合波束~\cite{Xiang2026BeamStructured}。在卫星系统中，相关研究包括固定星上波束成形与自适应地面预编码相结合的设计~\cite{Joroughi2017Onboard}、联合DFT选束与线性预编码~\cite{Ha2022JointDFT}，以及面向多星协作的用户中心选束与预编码~\cite{Ha2024UserCentric}。基于统计CSI的设计进一步结合方向选束与预编码~\cite{Dong2025Beamspace}，并拓展至多星多流传输~\cite{Wang2026Multistream}。这些研究通过简化射频硬件或在低维空间中进行预编码，降低了大阵列传输的计算开销。对于千波束并发传输，挑战在于如何在低维处理中保留灵活波束指向和用户间干扰抑制所需的空间自由度，并利用卫星运动引起的信道演化规律进一步降低预编码更新开销。
Large antenna arrays and highly concurrent transmission have motivated research into low-complexity precoding architectures.
Hybrid analog-digital precoding~\cite{You2022Hybrid} and emerging microwave linear analog computers (MiLACs)~\cite{Wang2026MiLAC} reduce radio-frequency (RF) chain requirements through analog beamforming and tunable microwave networks, respectively.
However, under linear precoding, the number of independent spatial data streams is limited by the number of RF chains, so supporting a thousand concurrent streams still requires many such chains within the mass budget of the satellite payload.
At the signal-processing level, multi-layer precoding assigns intercell interference suppression, desired-signal beamforming, and intracell multiuser precoding to separate layers \cite{Alkhateeb2017MultiLayer}. Joint spatial division and multiplexing uses channel covariance to design a prebeamformer, followed by multiuser precoding on the reduced-dimensional effective channel~\cite{Adhikary2013JSDM}.
{Similarly,} beamspace transmission precodes user data over selected beams, reducing the precoding dimensions. Specifically, per-user sparse beamspace precoding selects a small number of discrete Fourier transform (DFT) beams for each user~\cite{Gonultas2021Hardware}, while beam-structured precoding selects and combines beams from a sampled steering-vector dictionary~\cite{Xiang2026BeamStructured}. In satellite systems, related studies include {fixed onboard beamforming with adaptive on-ground precoding~\cite{Joroughi2017Onboard},} joint DFT beam selection and linear precoding~\cite{Ha2022JointDFT}, and user-centric beam selection and precoding for multi-satellite cooperation~\cite{Ha2024UserCentric}. Designs based on sCSI further combine angle-based beam selection with precoding~\cite{Dong2025Beamspace} and extend to multi-satellite multi-stream transmission~\cite{Wang2026Multistream}. 
These studies reduce the computational cost of large-array transmission by simplifying hardware or performing precoding in a lower-dimensional space.

% 中文：信道老化可能降低预编码性能~\cite{Omid2025DelayedCSI,Wang2024Aging}，而地固覆盖要求波束持续调整指向~\cite{ITUR2022M2514}。频繁重算预编码能够适应这些变化，但会增加星上计算开销。为降低更新开销，文献~\cite{Momani2026Updates}的混合波束成形方案在干扰泄漏超过门限时触发数字预编码更新。文献~\cite{Wu2023Update}则通过调整已有预编码的波束方向实现用户跟踪，并自适应设置完整重算的间隔。
{Channel aging can degrade precoding performance~\cite{Omid2025DelayedCSI,Wang2024Aging}, while Earth-fixed coverage requires continuous beam steering~\cite{ITUR2022M2514}.} Frequent precoder recomputation accommodates these changes but increases onboard computational cost. To reduce update overhead, the hybrid beamforming scheme in~\cite{Momani2026Updates} triggers digital precoder updates when interference leakage exceeds a threshold. The method in~\cite{Wu2023Update} adjusts the beam directions of existing precoders to track users and adaptively sets the precoder update interval.

% 中文：现有研究从信道信息、空间降维与动态更新预编码器等方面降低了传输开销。但对于TBLEO传输，如何在降低空间处理复杂度的同时保留灵活波束指向与多用户干扰抑制所需的空间自由度，并利用卫星运动引起的信道演化规律进一步降低更新开销，仍是关键挑战。为支撑这一架构设计，还需要从空间与时间两个维度统一刻画传输性能，揭示传输性能与计算复杂度之间的权衡。因此，千波束卫星传输亟需一种兼顾灵活指向与干扰抑制的新型架构，突破大规模空间处理与频繁权值更新带来的计算瓶颈。
Existing studies reduce transmission overhead through channel information, spatial dimensionality reduction, and dynamic {precoder} updates. For TBLEO transmission, the remaining key challenge is to reduce spatial processing complexity while preserving the degrees of freedom needed for flexible beam steering and multiuser interference suppression, and to exploit the predictable evolution of the channel as the satellite moves to further reduce update costs. Guiding the design of such an architecture also requires a unified characterization of transmission performance across space and time to reveal the tradeoff between performance and computational complexity. Thousand-beam satellite transmission therefore calls for a new architecture that supports flexible steering and interference suppression while overcoming the computational bottlenecks of large-scale spatial processing and frequent weight updates.
% 中文：为此，本文面向千量级并发数据流的TBLEO系统提出分层多波束传输（LaMT）架构，建立系统的理论框架并构建相应算法，以在保持高传输性能的同时降低传输复杂度。本文的主要贡献如下：
In this paper, we propose a layered multibeam transmission (LaMT) architecture for TBLEO systems. {We develop a comprehensive theoretical framework and corresponding algorithms to enable low-complexity transmission while maintaining high performance.} The main contributions {of this paper} are summarized as follows:
\begin{itemize}
% 中文：LaMT 是一种支持灵活波束指向与多用户干扰抑制的低复杂度传输架构。三层分别采用码本波束成形、低复杂度稀疏波位合成和低维分组预编码，实现固定波束生成、地固波位跟踪与干扰抑制。各层处理规模与更新频率可独立配置，以适应未来超大阵列与密集波束卫星系统。
\item \textbf{Architecture Overview:} {The LaMT is a low-complexity transmission architecture that supports} flexible beam steering and multiuser interference suppression. Its three layers employ codebook-based beamforming \textit{(layer 1, L1)}, low-complexity sparse position-beam synthesis \textit{(layer 2, L2)}, and reduced-dimensional groupwise precoding \textit{(layer 3, L3)} for fixed-beam generation, Earth-fixed position tracking, and interference suppression, respectively. Processing dimensions and update frequencies can be independently configured across layers to accommodate future satellite systems with very large antenna arrays and dense multibeam coverage.

% 中文：该架构在空间设计上将稀疏波束合成与分组预编码相结合，以实现低复杂度传输。我们建立相对于直接阵元域预编码的统一期望和频谱效率差表达式及其界，刻画不同L2波位合成设计引起的空间性能损失。
% 我们设计用户分组与各组波位波束选择方法，结合用于核加权合成的L2选束与L3分组预编码，构建静态LaMT算法。
\item \textbf{Spatial Design:} {It is designed to combine sparse beam synthesis with groupwise precoding for low-complexity transmission.} 
We derive a unified expression and bounds for the {difference in expected sum SE} relative to direct antenna-domain precoding, characterizing the spatial performance loss incurred by different L2 designs. 
We design a kernel-weighted sparse beam synthesis method for L2, a low-complexity precoder for L3, and methods for grouping users and selecting position beams for L3, yielding the static LaMT algorithm.

% 中文：该架构通过多时间尺度更新，使 L2 能在两次 L3 预编码更新之间随卫星运动跟踪地固波位。我们推导L2跟踪后重算与复用联合ZF的期望和频谱效率差，揭示波束响应变化如何影响有用信号增益以及旧权值对干扰的抵消效果。在此基础上，我们构建采用独立L2跟踪与L3预编码更新周期的动态LaMT算法，并给出两次重算之间对复用权值的一阶响应修正。
\item \textbf{Temporal Design:} 
{It allows L2 and L3 to update on different timescales so that L2 can track} Earth-fixed positions between L3 precoder updates as the satellite moves. To characterize the performance cost of L3 weight reuse, we compare the {expected sum SE values} obtained with recomputed and reused weights on the same L2 tracked beams and quantify the respective contributions of changes in desired signal gain and residual interuser interference {to this difference}. To address the response error caused by L3 weight reuse, we derive a first-order response correction. The proposed dynamic LaMT algorithm tracks Earth-fixed positions in L2 and can apply this correction between full L3 updates.

% 中文：在代表性仿真设置下，静态LaMT以阵元域预编码2.84%的逐符号等效复乘次数达到其92.6%的平均和频谱效率。动态LaMT以周期性重算的阵元域预编码基线0.253%的累计更新时间达到其92.0%的平均和频谱效率。仿真还验证了空间与时间分析，并展示了核加权合成和响应修正的收益。
\item \textbf{Numerical Results:} 
In representative simulations, static LaMT retains 92.6\% of the antenna-domain baseline's average {sum SE} using 2.84\% of its per-symbol equivalent complex multiplications. Dynamic LaMT retains 92.0\% of the periodically recomputed antenna-domain baseline's average {sum SE} using 0.253\% of its cumulative update time.
The simulations also validate the spatial and temporal analyses and demonstrate the benefits of kernel-weighted synthesis and response correction.
\end{itemize}
\vspace{-1mm}
% 中文：第二、三节分别介绍系统模型和LaMT架构。第四、五节分别给出静态和动态LaMT的理论设计准则与算法。第六节讨论硬件实现，第七节给出数值结果，第八节总结全文。
This paper is organized as follows. Sections~\ref{sec:model} and~\ref{sec:architecture} present the system model and LaMT architecture, respectively. Sections~\ref{sec:spatial} and~\ref{sec:temporal} develop theoretical design principles and algorithms for static and dynamic LaMT, respectively. {Section~\ref{sec:hardware} discusses hardware implementation.} Section~\ref{sec:results} presents numerical results{, and Section~\ref{sec:conclusion} concludes.}

\vspace{-1mm}
% 中文：x、粗体x和粗体X分别表示标量、列向量和矩阵。T、*、H和dagger分别表示转置、共轭、共轭转置和Moore-Penrose伪逆。||x||_2和||X||_F分别表示欧几里得范数和Frobenius范数。otimes表示Kronecker积，diag(a)表示以a为对角元素的对角矩阵。E表示期望，range(A)表示A的列空间。A succeq B表示A-B为Hermitian半正定矩阵；A succ 0表示A为Hermitian正定矩阵。
\textit{Notation}: $x$, $\mathbf x$, and $\mathbf X$ denote a scalar, a column vector, and a matrix, respectively. $(\cdot)^T$, $(\cdot)^*$, $(\cdot)^H$, and $(\cdot)^\dagger$ denote the transpose, conjugate, conjugate transpose, and Moore-Penrose pseudoinverse, respectively. $\|\mathbf x\|_2$ and $\|\mathbf X\|_{\rm F}$ denote the Euclidean and Frobenius norms, respectively. $\otimes$ denotes the Kronecker product. $\diag(\mathbf a)$ is the diagonal matrix with diagonal $\mathbf a$. $\E$ denotes expectation. $\range(\mathbf A)$ denotes the column space of $\mathbf A$. $\mathbf A\succeq\mathbf B$ means $\mathbf A-\mathbf B$ is Hermitian positive semidefinite. $\mathbf A\succ\mathbf0$ means $\mathbf A$ is Hermitian positive definite.

% 中文：系统模型。
\vspace{-1.7mm}
\section{System Model}\label{sec:model}
\vspace{-0.5mm}

% 中文：信道模型。
\vspace{-1mm}
\subsection{Channel Model}
\vspace{-1mm}
% 中文：考虑一颗配备均匀矩形阵列的低轨卫星，该阵列由 $N=N_x\times N_y$ 个阵元组成。卫星在同一时频资源上向 K 个单天线用户各发送一条独立数据流。用户索引记为 $k\in\mathcal K\triangleq\{1,\ldots,K\}$。
We consider {an} LEO satellite equipped with {a uniform rectangular array with $N=N_x\times N_y$ elements}, transmitting one independent data stream to each of $K$ single-antenna users on the same time-frequency resource. {We index the users by $k\in\mathcal K\triangleq\{1,\ldots,K\}$.}
% 中文：假设各用户终端完成时延与多普勒补偿，下行信道向量建模为
{Assuming delay and Doppler compensation at each user terminal~\cite{Zhu2026Synchronization,You2020LEO}, the downlink channel vector is modeled as}~\cite{Wang2026Distributed,You2020LEO}
\begin{equation}\label{eq:rician}
\mathbf h_k(t)=g_k(t)\mathbf v_k(t),
\end{equation}
% REVIEW gamma-t 1: 平均信道功率显式依赖时间，并标明期望变量。
% 中文：其中g_k(t)为复信道增益，v_k(t)属于C^N为单位范数阵列响应。我们假设散射体位于用户k附近，因此从卫星看，通往该用户的各条路径具有近似相同的出射方向。我们据此用共同的阵列响应v_k(t)表示这些路径。增益g_k(t)包含视距和非视距分量，采用莱斯衰落模型，莱斯因子为kappa_k，平均信道功率为gamma_k(t)=E_{g_k(t)}|g_k(t)|²。我们采用自由空间路径损耗、发射阵元与接收天线增益以及发射阵元数N对gamma_k(t)建模。
where $g_k(t)$ is the complex channel gain and $\mathbf v_k(t)\in\mathbb C^N$ is the unit-norm array response. {We assume that the scatterers lie near user $k$, so the paths to this user depart the satellite in nearly the same direction. We therefore use a common array response $\mathbf v_k(t)$ for these paths}~\cite{You2020LEO,3GPP_TR_38_811,Li2022Downlink}. The gain $g_k(t)$ comprises line-of-sight (LoS) and non-line-of-sight (NLoS) components and is modeled as Rician fading with factor $\kappa_k$ and average channel power $\gamma_k(t)=\E\{|g_k(t)|^2\}$~\cite{You2020LEO,3GPP_TR_38_811}. We model $\gamma_k(t)$ using free-space path loss, transmit element and receive antenna gains, and the transmit array size $N$.

% 中文：阵列响应由地面位置相对于卫星阵列的方向决定。令p_s(t)为卫星位置，p属于R³为同一地固坐标系中任意固定地面点的位置。对于位于p的地面点，定义其相对于卫星阵列的方向余弦向量为
The array response depends on the direction toward a ground location relative to the satellite array. Let $\mathbf p_{\rm s}(t)$ denote the satellite position and $\mathbf p\in\mathbb R^3$ the position of any fixed ground point in the same Earth-fixed coordinate system. {For a ground point at $\mathbf p$, define the direction-cosine vector relative to the satellite array as}
\begin{equation}\label{eq:direction}
{\boldsymbol\theta(\mathbf p,t)\triangleq
[\mu(\mathbf p,t),\,\nu(\mathbf p,t)]^T,}
\end{equation}
% 中文：其中，mu(p,t)和nu(p,t)分别是从卫星指向该地面点的单位向量沿时刻t的阵列x轴和y轴的分量。对于位置为p_k的用户k，记theta_k(t)=theta(p_k,t)=[mu_k(t),nu_k(t)]^T。地面波位b是位于p_b^pos的预设波束指向目标，其相对于卫星阵列的方向为theta_b(t)=theta(p_b^pos,t)=[mu_b(t),nu_b(t)]^T。
{where $\mu(\mathbf p,t)$ and $\nu(\mathbf p,t)$ are the components of the unit vector $(\mathbf p-\mathbf p_{\rm s}(t))/\|\mathbf p-\mathbf p_{\rm s}(t)\|_2$ along the array $x$- and $y$-axes at time $t$, respectively.} For user $k$ at $\mathbf p_k$, write $\boldsymbol\theta_k(t)=\boldsymbol\theta(\mathbf p_k,t)=[\mu_k(t),\nu_k(t)]^T$. Ground position ${b\in\mathcal B\triangleq\{1,\ldots,B\}}$ is a prescribed beam-pointing target at $\mathbf p_b^{\rm pos}$, with direction $\boldsymbol\theta_b(t)=\boldsymbol\theta(\mathbf p_b^{\rm pos},t)=[\mu_b(t),\nu_b(t)]^T$ relative to the satellite array.
% 中文：对于阵列x轴和y轴的阵元间距d_x与d_y，以阵列中心为相位参考，用户k的阵列响应为
For element spacings $d_x$ and $d_y$ along these axes, the array response toward user $k$ is
\begin{equation}\label{eq:steering}
\begin{gathered}
\mathbf v_k(t)=\mathbf v_{N_y}(\nu_k(t);d_y)\otimes
\mathbf v_{N_x}(\mu_k(t);d_x),\\
[\mathbf v_M(\eta;d)]_{m+1}
=e^{-\mathrm j\frac{2\pi}{\lambda}(m-\frac{M-1}{2})d\eta}/\sqrt M,
\end{gathered}
\end{equation}
% 中文：其中，$\eta$ 为相应阵列轴上的方向余弦，沿 $x$ 轴取 $\mu_k(t)$，沿 $y$ 轴取 $\nu_k(t)$。$\lambda$ 为波长，$m=0,\ldots,M-1$。
where {$\eta$ is the direction cosine along the corresponding array axis ($\mu_k(t)$ for $x$ and $\nu_k(t)$ for $y$),} $\lambda$ is the wavelength, and $m=0,\ldots,M-1$.
% 中文：将各用户的阵列响应按行组成用户阵列响应矩阵V(t)=[v_1(t),...,v_K(t)]^T，其维度为K×N。信道矩阵H(t)=[h_1(t),...,h_K(t)]^T与对角信道增益矩阵G(t)满足
Stacking the user array responses as rows gives the user array-response matrix $\mathbf V(t)=[\mathbf v_1(t),\ldots,\mathbf v_K(t)]^T\in\mathbb C^{K\times N}$. The channel matrix $\mathbf H(t)=[\mathbf h_1(t),\ldots,\mathbf h_K(t)]^T$, with diagonal channel-gain matrix $\mathbf G(t)$, factors as
\begin{equation}\label{eq:channel-factorization}
\mathbf H(t)=\mathbf G(t)\mathbf V(t),\quad
\mathbf G(t)=\diag(g_1(t),\ldots,g_K(t)).
\end{equation}
% 中文：LaMT各层均无需发射端掌握瞬时信道矩阵H(t)。我们假设发射端仅掌握用户方向集合和预设地面波位方向集合，二者可根据卫星星历、阵列姿态以及用户和波位的地面坐标，通过式direction计算得到。
{None of the LaMT layers requires the transmitter to know the instantaneous channel matrix \(\mathbf H(t)\). We assume that only the user directions $\{\boldsymbol\theta_k(t)\}_{k\in\mathcal K}$ and prescribed ground-position directions $\{\boldsymbol\theta_b(t)\}_{b\in\mathcal B}$ are available at the transmitter and can be computed via \eqref{eq:direction} from the satellite ephemeris, array attitude, and ground coordinates of the users and positions.}

% 中文：接收信号模型。
\vspace{-3mm}
\subsection{Received Signal Model}

% 中文：记w_j(t)为用户j的单位范数预编码向量，其第n个元素为第n个发射阵元对该用户数据流施加的权值。我们将这种按发射阵元表示预编码权值的方式称为天线域表示。各数据流的功率p_j(t)>=0满足sum_j p_j(t)<=P_T。记W(t)=[w_1(t),...,w_K(t)]，功率分配矩阵P(t)=diag(p_1(t),...,p_K(t))，则发射权值矩阵为Wbar(t)=W(t)P(t)^{1/2}。对于由相互独立、零均值且单位方差的数据符号组成的向量s(t)=[s_1(t),...,s_K(t)]^T，接收信号向量为
{Let $\mathbf w_j(t)$ denote the unit-norm precoding vector for user $j$, whose $n$th entry is the weight applied to its data stream at transmit antenna element $n$. We call this the \textit{antenna-domain representation} of the precoder.}
{The stream powers} $p_j(t)\ge0$ {satisfy} $\sum_{j=1}^{K}p_j(t)\le P_{\rm T}$. With $\mathbf W(t)=[\mathbf w_1(t),\ldots,\mathbf w_K(t)]$ and power-allocation matrix $\mathbf P(t)=\diag(p_1(t),\ldots,p_K(t))$, the transmit-weight matrix is $\bar{\mathbf W}(t)=\mathbf W(t)\mathbf P^{1/2}(t)$. For the data vector $\mathbf s(t)=[s_1(t),\ldots,s_K(t)]^T$, the received signal vector is
\begin{equation}\label{eq:receive}
\mathbf y(t)=\mathbf H(t)\mathbf W(t)\mathbf P^{1/2}(t)\mathbf s(t)+\mathbf n(t),
\end{equation}
% 中文：其中y(t)=[y_1(t),...,y_K(t)]^T，n(t)=[n_1(t),...,n_K(t)]^T，n_k(t)服从CN(0,sigma_k²)，为用户k的加性高斯噪声。
where $\mathbf y(t)=[y_1(t),\ldots,y_K(t)]^T$ and $\mathbf n(t)=[n_1(t),\ldots,n_K(t)]^T$, with $n_k(t)\sim\CN(0,\sigma_k^2)$ denoting the additive noise at user $k$.
% 中文：用户k的接收信干噪比为
The received signal-to-interference-plus-noise ratio (SINR) of user $k$ is
\begin{equation}\label{eq:spatial-sinr}
\mathrm{SINR}_k(t)=\frac{p_k(t)|\mathbf h_k(t)^T\mathbf w_k(t)|^2}{\sum_{j\ne k}p_j(t)|\mathbf h_k(t)^T\mathbf w_j(t)|^2+\sigma_k^2}.
\end{equation}
% 中文：频谱效率（SE）的单位为 bit/s/Hz。瞬时和频谱效率及其期望分别为
{The instantaneous sum SE and its expectation are given by}
\begin{equation}\label{eq:rate}
R(t)=\sum_{k\in\mathcal K}\log_2(1+\mathrm{SINR}_k(t)),\ \ 
\bar R(t)=\E_{\mathbf H(t)}\{R(t)\}.
\end{equation}

% 中文：分层多波束传输架构。
\vspace{-3mm}
\section{LaMT Architecture}\label{sec:architecture}

% 中文：LaMT架构总览。
\subsection{LaMT Architecture Overview}\label{subsec:architecture-overview}

\begin{figure*}[!t]
\centering
\includegraphics[width=0.85\textwidth]{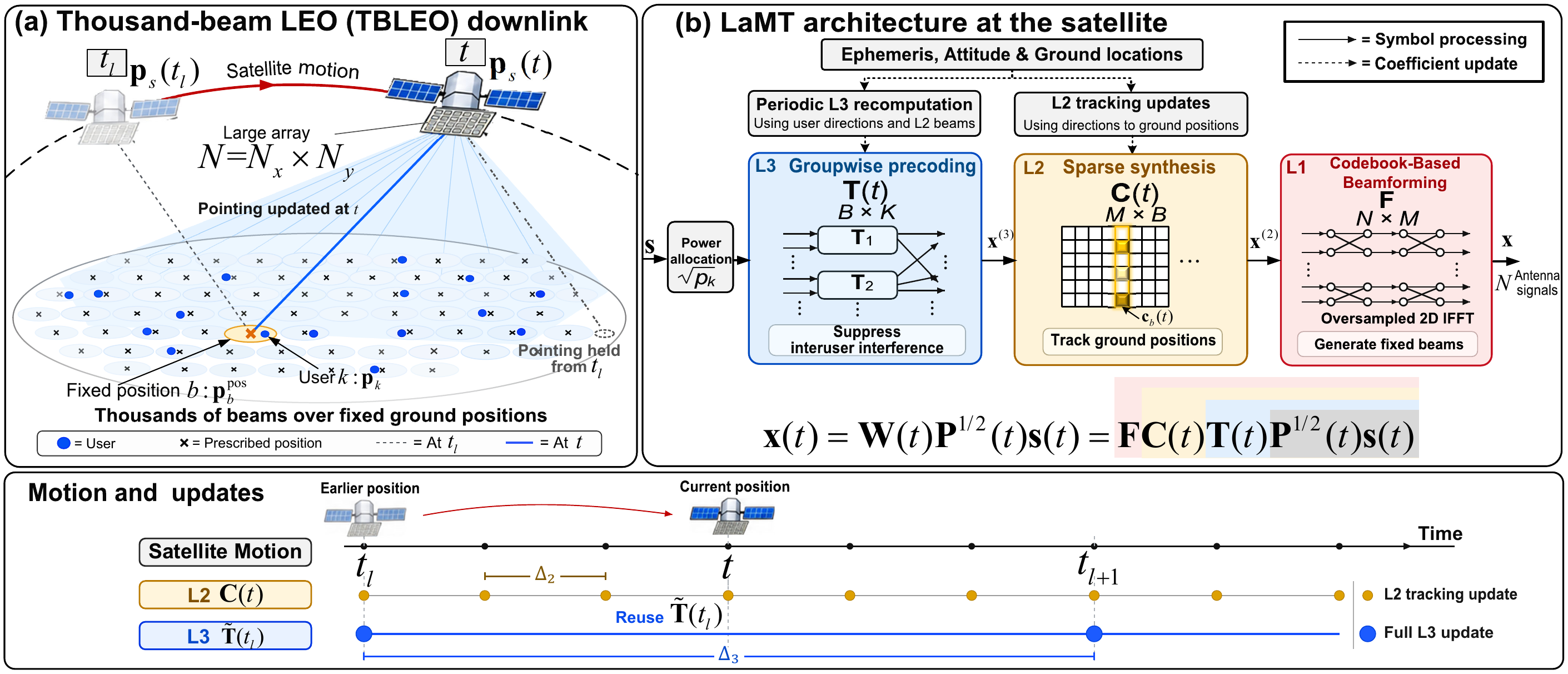}
% 中文：卫星下行场景与LaMT架构。
\vspace{-1mm}
\caption{Satellite downlink scenario and LaMT architecture.}\label{fig:compact-architecture}
\vspace{-6mm}
\end{figure*}

% 中文：LaMT架构包括码本波束成形、稀疏波位波束合成与分组预编码三层。如图 1 所示，LaMT 的三个层通过以下分解实现第二节定义的阵元域预编码矩阵 W(t)。
{The LaMT architecture comprises three layers:} codebook-based beamforming, sparse position-beam synthesis, and groupwise precoding. {As shown in \figref{fig:compact-architecture}, the three LaMT layers implement the antenna-domain precoding matrix $\mathbf W(t)$ defined in Section~\ref{sec:model} through the following factorization.}
\begin{equation}\label{eq:three-layer}
\begin{aligned}
\text{\textbf{LaMT:}}\ \ 
\mathbf W(t)=\underbrace{\mathbf F}_{N\times M}
\underbrace{\mathbf C(t)}_{M\times B}
\underbrace{\mathbf T(t)}_{B\times K}=\mathbf B(t)\mathbf T(t),
\end{aligned}
\end{equation}
% 中文：其中N、M、B、K分别为阵元数、固定波束数、地面波位数和服务用户数。矩阵F、C(t)和T(t)分别实现第一、二、三层，简记为L1、L2、L3。L1提供相对于卫星阵列指向固定的码本波束。随着卫星运动，L2更新C(t)第b列的系数，将至多L_b<<M个码本波束合成为一个跟踪地固波位b的波束。各波位波束构成矩阵B(t)=F C(t)的各列。L3根据用户对这些波束的响应设计分组预编码权值，以抑制用户间干扰。
where $N$, $M$, $B$, and $K$ denote the numbers of antenna elements, fixed beams, ground positions, and served users, respectively.
The matrices $\mathbf F$, $\mathbf C(t)$, and $\mathbf T(t)$ implement {layers} 1, 2, and 3, abbreviated as L1, L2, and L3. 
{L1 provides codebook beams with fixed directions relative to the satellite array. As the satellite moves, L2 updates the coefficients in column $b$ of $\mathbf C(t)$ to combine at most $L_b\ll M$ codebook beams into a beam that tracks Earth-fixed position $b$. The resulting position beams form the columns of $\mathbf B(t)\triangleq\mathbf F\mathbf C(t)$. L3 uses the user responses to these beams to design groupwise precoding for interference suppression.}
% 中文：传输时，数据向量s(t)先由P(t)^{1/2}进行功率加权，再依次经过L3、L2和L1处理，得到阵元发射信号x(t)。
For transmission, the data vector $\mathbf s(t)$ is scaled by $\mathbf P^{1/2}(t)$ and then processed by L3, L2, and L1 in sequence, yielding the antenna transmit signal \(\mathbf x(t)=\mathbf F\mathbf C(t)\mathbf T(t)\mathbf P^{1/2}(t)\mathbf s(t)\).
% 中文：本文在数字基带中实现全部三层，并在第六节讨论该架构对硬件实现的意义。
{We implement all three LaMT layers in digital baseband and discuss the hardware implications of the layered architecture in Section~\ref{sec:hardware}.}

% 中文：第一层：码本波束成形。
\vspace{-3mm}
\subsection{Layer 1: Codebook-Based Beamforming}

% 中文：第一层沿用卫星载荷中的码本波束成形方式，为后续波位波束合成与分组预编码提供共享固定波束。这些波束相对于卫星的指向固定，其地面覆盖随卫星运动而变化。
L1 uses codebook-based beamforming, as in satellite payloads~\cite{Ha2022JointDFT,Ha2024UserCentric}, to provide shared fixed beams for subsequent position-beam synthesis and groupwise precoding. These beams have fixed pointing directions relative to the satellite, while their ground footprints move with the satellite.
% 中文：本文通过过采样二维DFT码本与固定阵元幅度补偿实现L1，其波束成形矩阵为
We implement L1 using an oversampled two-dimensional DFT codebook with fixed elementwise amplitude compensation, giving the beamforming matrix
\begin{equation}\label{eq:architecture-dft-codebook}
\text{\textbf{Beamforming:}}\,
\mathbf F\!=\!\mathbf D\bigl(\mathbf F_{N_y,M_y}\otimes\mathbf F_{N_x,M_x}\bigr),
\end{equation}
% 中文：其中，M_x≥N_x 和 M_y≥N_y 分别表示两个方向余弦轴上的 DFT 网格点数。从两轴各取一个网格点，就确定一个固定波束方向，共有 M=M_xM_y 个方向。在阵列规模不变的情况下，增大M_x和M_y可使码本波束的指向更密。对于a属于{x,y}，一维DFT矩阵F_Na,Ma属于C^{N_a×M_a}的元素在0<=m<N_a、0<=n<M_a时为
{where $M_x\ge N_x$ and $M_y\ge N_y$ denote the numbers of DFT grid points along the two direction-cosine axes. Each pair of grid points specifies one of the $M=M_xM_y$ fixed beam directions.}
% 中文：码本波束以n∈mathcal M={1,...,M}索引，其中f_n表示F的第n列。
The codebook beams are indexed by $n\in\mathcal M\triangleq\{1,\ldots,M\}$, with $\mathbf f_n$ denoting column $n$ of $\mathbf F$.
{For a fixed array, increasing $M_x$ and $M_y$ provides more closely spaced codebook beam directions~\cite{Vasquez2025FFT}.}
For $a\in\{x,y\}$, the one-dimensional DFT matrix $\mathbf F_{N_a,M_a}\in\mathbb C^{N_a\times M_a}$ has entries, for $0\le m<N_a$ and $0\le n<M_a$,
\begin{equation}\label{eq:architecture-dft-entries}
[\mathbf F_{N_a,M_a}]_{m+1,n+1}
=e^{\mathrm j2\pi mn/M_a}/\sqrt{N_a}.
\end{equation}
% 中文：固定对角矩阵D为L2波束合成提供逐阵元幅度补偿，由所有波位波束共享，其设计见小节spatial-kernel。当M_x=N_x、M_y=N_y且D=I_N时，F退化为酉DFT矩阵F_N。
The fixed diagonal matrix $\mathbf D\in\mathbb R^{N\times N}$ provides elementwise amplitude compensation for L2 beam synthesis ${\bf C}(t)$, and its design is presented in Section~\ref{subsec:spatial-kernel}. With $M_x=N_x$, $M_y=N_y$, and $\mathbf D=\mathbf I_N$, $\mathbf F$ reduces to the unitary DFT matrix $\mathbf F_N=\mathbf F_{N_y,N_y}\otimes\mathbf F_{N_x,N_x}$.
% 中文：L2输出的波束域信号为x^{(2)}(t)=C(t)T(t)P(t)^{1/2}s(t)。L1采用快速傅里叶变换（FFT）实现，先对该信号做一次M_x×M_y的二维逆FFT（IFFT），再沿x轴保留前N_x个输出、沿y轴保留前N_y个输出，并进行相应缩放，得到经D加权之前的天线域信号(F_{N_y,M_y}⊗F_{N_x,M_x})x^{(2)}(t)。随后乘以D，得到天线发射向量x(t)=F x^{(2)}(t)。逐符号计算复杂度为O(M log_2 M+N)。
The beam-domain signal at the L2 output is $\mathbf x^{(2)}(t)=\mathbf C(t)\mathbf T(t)\mathbf P^{1/2}(t)\mathbf s(t)$. 
L1 uses the fast Fourier transform (FFT), first applying {an} $M_x\times M_y$ inverse FFT (IFFT) to the beam-domain signal $\mathbf x^{(2)}(t)$. 
It retains the first $N_x$ outputs along the $x$-axis and the first $N_y$ along the $y$-axis and scales them to obtain $(\mathbf F_{N_y,M_y}\otimes\mathbf F_{N_x,M_x})\mathbf x^{(2)}(t)$, the antenna-domain signal before weighting by $\mathbf D$.
Applying $\mathbf D$ then yields the antenna transmit vector $\mathbf x(t)=\mathbf F\mathbf x^{(2)}(t)$. The per-symbol complexity is $O(M\log_2M+N)$.

% 中文：第二层：稀疏波位波束合成。
\vspace{-3mm}
\subsection{Layer 2: Sparse Position-Beam Synthesis}

% 中文：在低轨卫星系统中，为持续覆盖同一地面区域，波束指向需随卫星运动而调整。针对这一需求，我们在 LaMT 中设计了 L2，通过更新少量固定 L1 码本波束的合成系数，跟踪各地固波位。
In LEO systems, maintaining coverage of a fixed ground area requires steering the beam as the satellite moves~\cite{TR38821}. In LaMT, we design L2 to track each Earth-fixed position by updating the synthesis coefficients of a small set of fixed L1 codebook beams.
% 中文：对于每个地面波位b∈mathcal B，所选码本波束的索引集合为S_b(t)⊆mathcal M，满足|S_b(t)|≤L_b，其中L_b为合成波位b波束所用码本波束的数量上限。第二层通过合成系数c_n,b(t)对这些波束加权求和，形成波位波束：
For each ground position $b\in\mathcal B$, the selected codebook beams are indexed by $\mathcal S_b(t)\subseteq\mathcal M$, with $\lvert\mathcal S_b(t)\rvert\le L_b$, where $L_b$ is the maximum number of codebook beams used to synthesize the beam for position $b$. L2 combines these beams using synthesis coefficients $c_{n,b}(t)$ to form
\begin{equation}\label{eq:architecture-beam-synthesis}
\text{\textbf{Beam Synthesis:}}\ \ 
\mathbf b_b(t)
\!=\!\mathbf F\mathbf c_b(t)
\!=\!\sum_{n\in\mathcal S_b(t)}c_{n,b}(t)\mathbf f_n,
\end{equation}
% 中文：其中b_b(t)为B(t)的第b列，c_b(t)为M维合成系数向量，集合外元素为零；各波位的系数向量组成C(t)=[c_1(t),...,c_B(t)]。
where $\mathbf b_b(t)\triangleq[\mathbf B(t)]_{:,b}$ is the synthesized beam for position $b$, and $\mathbf c_b(t)\in\mathbb C^M$ is its synthesis coefficient vector, with zero entries outside $\mathcal S_b(t)$. These vectors form the L2 synthesis matrix $\mathbf C(t)=[\mathbf c_1(t),\ldots,\mathbf c_B(t)]$.

% 中文：令v_b(t)表示由式steering和式direction确定的、朝向地面波位b的阵列响应。L2用至多L_b个固定码本波束合成单位范数波束，以逼近v_b(t)^*。
Let $\mathbf v_b(t)$ denote the array response toward ground position $b$, defined by \eqref{eq:steering} and \eqref{eq:direction}. L2 approximates $\mathbf v_b(t)^*$ with a unit-norm beam synthesized from at most $L_b$ fixed codebook beams.
% 中文：每个波位至多使用L_b个固定波束，使L2系数存储量与逐符号复乘次数由MB降至至多sum_b L_b。第四节分析波位合成对和频谱效率的影响并给出具体设计。
Using at most $L_b$ fixed beams per position reduces L2 coefficient storage and complex multiplications per symbol from $MB$ to at most $\sum_b L_b$. Section~\ref{sec:spatial} analyzes the impact of position-beam synthesis on {sum SE} and develops the corresponding design.

% 中文：第三层：分组预编码。
\vspace{-3mm}
\subsection{Layer 3: Groupwise Precoding}\label{subsec:architecture-groupwise}
\vspace{-1mm}

\begin{figure}[!t]
\centering
\includegraphics[width=0.85\columnwidth]{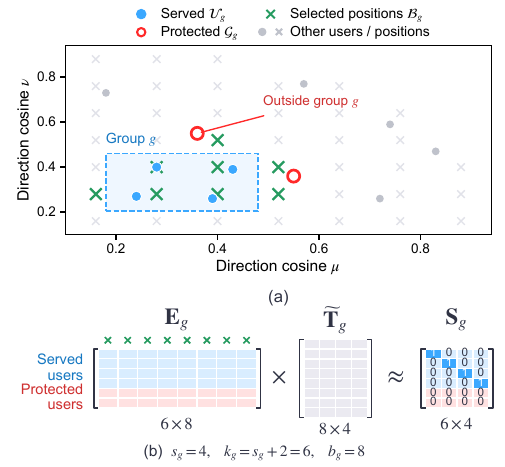}
% 中文：L3分组设计示例，含4个服务用户、2个保护用户和8个所选波位。(a)用户与波位选择；(b)小节spatial-groupwise中的分组预编码设计，目标响应为 $\mathbf S_g$。
\vspace{-3mm}
\caption{L3 groupwise design with four served users, two protected users, and eight selected positions: (a) user and position selection; (b) groupwise precoding design in Section~\ref{subsec:spatial-groupwise} {with target responses $\mathbf S_g$}.}\label{fig:group-design-illustration}
\vspace{-6mm}
\end{figure}

% 中文：L2波位指向控制不足以抑制用户间干扰。为此，我们设计L3分组预编码，在抑制干扰的同时限制联合处理规模。
L2 pointing control alone is insufficient to suppress interuser interference. We therefore design L3 groupwise precoding to suppress interference while limiting the scale of joint processing.
% 中文：将用户索引集合 $\mathcal K$ 划分为G个互不重叠的组U_g，g∈G={1,...,G}，称U_g中的用户为组g的服务用户，人数为 $s_g=\lvert\mathcal U_g\rvert$。为该组选择波位波束，对应的波位索引集合为B_g⊆B，其中b_g=|B_g|，对应波束矩阵为B_g(t)=[B(t)]_:,B_g。L3预编码矩阵T_g(t)组合这些波束，形成该组服务用户的阵元域预编码向量。
Partition the user index set ${\mathcal K}$ into $G$ disjoint groups $\mathcal U_g$, $g\in\mathcal G\triangleq\{1,\ldots,G\}$, calling the $s_g=\lvert\mathcal U_g\rvert$ users in $\mathcal U_g$ the \textit{served users} of group $g$.
Let $\mathcal B_g\subseteq\mathcal B$ contain the indices of the position beams selected for group $g$, with $b_g=|\mathcal B_g|$ and beam matrix $\mathbf B_g(t)=[\mathbf B(t)]_{:,\mathcal B_g}\in\mathbb C^{N\times b_g}$. 
The L3 precoding matrix $\mathbf T_g(t)=[\mathbf T(t)]_{\mathcal B_g,\mathcal U_g}\in\mathbb C^{b_g\times|\mathcal U_g|}$ combines these beams to form the antenna-domain precoding for the served users:
\begin{equation}\label{eq:group-structure}
\text{\textbf{Groupwise Precoding:}}\quad
[\mathbf W(t)]_{:,\mathcal U_g}=\mathbf B_g(t)\mathbf T_g(t),
\end{equation}
% 中文：其中T_g(t)=[T(t)]_{B_g,U_g}为组g的第三层预编码矩阵。
where $\mathbf T_g(t)$ is the L3 precoding matrix for group $g$.
% 中文：我们设计T_g(t)以向服务用户U_g传输信号并抑制其相互干扰。受局部部分迫零（ZF）中选择性干扰抑制思想的启发，我们还限制对选定组外用户的干扰，称这些用户为保护用户G_g。设计所考虑的用户集合为I_g=U_g union G_g，其大小为k_g=|I_g|。
We design $\mathbf T_g(t)$ to deliver signals to the served users $\mathcal U_g$ and suppress interference among them. Motivated by the concept of selective interference suppression in local partial zero-forcing (ZF)~\cite{Interdonato2020LocalPZF}, we also limit interference to selected users outside group $g$, termed \textit{protected users} $\mathcal G_g$. The design considers the user set $\mathcal I_g=\mathcal U_g\cup\mathcal G_g$, with $k_g=|\mathcal I_g|$.
% 中文：图group-design-illustration(a)以一个组为例展示这些用户与波束的分配关系。
Fig.~\ref{fig:group-design-illustration}(a) illustrates these user and beam assignments for one group.

% 中文：记组g的未归一化第三层预编码矩阵为tilde T_g(t)，将全部G组的矩阵按各组分配的波位和服务用户填入tilde T(t)的对应子块：
Denote the unnormalized L3 precoding matrix for group $g$ by $\widetilde{\mathbf T}_g(t)$. Assemble the matrices of all $G$ groups in $\widetilde{\mathbf T}(t)$ according to their assigned positions and served users:
\begin{equation}\label{eq:group-assembly}
[\widetilde{\mathbf T}(t)]_{\mathcal B_g,\mathcal U_g}=\widetilde{\mathbf T}_g(t)\in\mathbb C^{b_g\times|\mathcal U_g|},\quad g\in\mathcal G.
\end{equation}
% 中文：上述所有组子块之外的元素为零。令tilde t_j(t)为tilde T(t)的第j列，即用户j的未归一化第三层预编码向量。为使阵元域预编码向量具有单位范数，对这些列进行缩放：
Entries outside these group submatrices are zero.
Let $\widetilde{\mathbf t}_j(t)$ denote column $j$ of $\widetilde{\mathbf T}(t)$, the unnormalized L3 precoding vector for user $j$. To obtain unit-norm antenna-domain precoding vectors, we scale these columns as
\begin{equation}\label{eq:compact-normalization}
\begin{aligned}
&\mathbf W(t)=\mathbf B(t)\mathbf T(t)
=\mathbf B(t)\widetilde{\mathbf T}(t)\boldsymbol\Gamma(t),\\
&\qquad\Gamma_{j,j}(t)=\|\mathbf B(t)\widetilde{\mathbf t}_j(t)\|_2^{-1},
\end{aligned}
\end{equation}
% 中文：其中T(t)=tilde T(t)Gamma(t)，Gamma(t)为对角归一化矩阵。归一化后，流功率p_j(t)按式power的总功率约束分配。
where $\mathbf T(t)=\widetilde{\mathbf T}(t)\boldsymbol\Gamma(t)$ and $\boldsymbol\Gamma(t)$ is the diagonal normalization matrix.
% 中文：第三层分组预编码将T属于C^{B×K}的联合设计转化为G个较小的组内设计问题，各组矩阵T_g属于C^{b_g×|U_g|}，可并行求解。
L3 groupwise precoding replaces the joint design of $\mathbf T\in\mathbb C^{B\times K}$ with $G$ smaller design problems for $\mathbf T_g\in\mathbb C^{b_g\times|\mathcal U_g|}$, which can be solved in parallel.

% 中文：分层更新与实现。
\vspace{-2mm}
\subsection{Layer Updates and Weight Reuse}\label{subsec:layer-updates}
\vspace{-1mm}
% 中文：如图compact-architecture所示，我们为LaMT设计了多时间尺度更新机制，将波束跟踪与预编码重算分离。在 L1 保持固定的情况下，L2 更新 \(\mathbf C(t)\) 以跟踪地固波位，更新周期根据波位相对于阵列的方向变化速率选取。我们在第~\ref{subsec:sim-temporal}~节考察该跟踪周期对平均和频谱效率的影响。L3在连续多次跟踪更新中复用预编码权值，并以更长的周期重算。该设计在持续跟踪波位的同时降低了累计预编码更新开销。令t_l为最近一次完整L3更新的时刻。若L3沿用在t_l计算的未归一化权值，且用户和波位索引保持不变，则时刻t的预编码矩阵为
We design a {multi-timescale} update scheme for LaMT that separates beam tracking from precoder recomputation, as shown in \figref{fig:compact-architecture}. {With L1 fixed, L2 updates $\mathbf C(t)$ to track the Earth-fixed positions at intervals chosen according to how rapidly their directions change relative to the array. In Section~\ref{subsec:sim-temporal}, we examine how this tracking interval affects the average sum SE.} L3 reuses its precoding weights across successive tracking updates and recomputes them on a longer timescale. This design maintains beam tracking while reducing the cumulative cost of precoder updates. Let $t_\ell$ denote the time of the most recent full L3 update. If L3 retains the unnormalized weights computed at $t_\ell$ and the user and position indices remain unchanged, the precoding matrix at time $t$ is
\begin{equation}\label{eq:held-weights}
\mathbf W(t)=\mathbf F\mathbf C(t)\widetilde{\mathbf T}(t_\ell)\boldsymbol\Gamma(t),
\end{equation}
% 中文：其中Gamma(t)按式compact-normalization对F C(t) tilde T(t_l)的各列进行归一化。第五节分析L3权值复用对和频谱效率的影响，并给出动态更新算法。
where $\boldsymbol\Gamma(t)$ normalizes the columns of $\mathbf F\mathbf C(t)\widetilde{\mathbf T}(t_\ell)$ according to \eqref{eq:compact-normalization}. Section~\ref{sec:temporal} analyzes how L3 reuse affects the {sum SE} and develops the dynamic update algorithm.

% 中文：空间设计准则。
\section{Spatial Design of LaMT Architecture}\label{sec:spatial}

% 中文：在给定时刻t，我们刻画LaMT的空间设计对传输性能的影响。我们提出一种新的L2稀疏波束合成方法，结合L3分组预编码，形成低复杂度静态LaMT算法。本节省略时间参数t。
At a given time \(t\), we characterize how the spatial design of LaMT affects the transmission performance. We develop a novel L2 sparse beam synthesis method with L3 groupwise precoding, yielding a low-complexity static LaMT algorithm. The time argument \(t\) is omitted throughout this section.

% 中文：空间性能刻画。
\vspace{-3mm}
\subsection{Spatial Performance Characterization}
\label{subsec:spatial-separability}
% 中文：为考察波位波束合成对期望和频谱效率的影响，各方案均采用联合 ZF 预编码，即联合计算全部 K 个用户的预编码权值。我们将阵元域预编码与针对相同B个地面波位的两种设计进行比较。精确波位波束合成直接实现每个目标波束，稀疏合成则用至多L_b个固定波束逼近波位b的目标波束。相应的波束矩阵为
To examine how position-beam synthesis affects the expected {sum SE}, we use \textit{joint ZF precoding} in each design, which computes the precoding weights for all $K$ users together. We compare antenna-domain precoding with two designs for the same $B$ ground positions. Exact position-beam synthesis realizes the target beam $\mathbf v_b^*$ at each position $b$, while sparse synthesis approximates it using at most $L_b$ fixed beams. For design $i$, the columns of $\mathbf B_i$ are the vectors that the precoder combines to form the transmit beam for each user:
\begin{equation}\label{eq:position-beam-cases}
\mathbf B_i=
\begin{cases}
\mathbf I_N, & i=\mathrm{ant},\\
[\mathbf v_1^*,\ldots,\mathbf v_B^*], & i=\mathrm{exact},\\
\mathbf F\mathbf C=[\mathbf F\mathbf c_1,\ldots,\mathbf F\mathbf c_B], & i=\mathrm{sparse},
\end{cases}
\end{equation}
% 中文：B_i的各列是方案i可用于合成用户发射波束的向量。其中v_b为波位b的阵列响应。
where $\mathbf v_b$ is the array response toward position $b$.
% 中文：假设J_i正定，方案i采用如下未归一化ZF预编码矩阵。
Assuming $\mathbf J_i\succ0$, we adopt the following unnormalized ZF precoding matrix for design $i$~\cite{Joham2005Linear}:
\begin{equation}\label{eq:position-joint-zf}
\begin{aligned}
\widetilde{\mathbf T}_i&=\mathbf B_i^\dagger\mathbf V^H\mathbf J_i^{-1},\ \ 
\mathbf J_i=\mathbf V\mathbf B_i\mathbf B_i^\dagger\mathbf V^H\in\mathbb C^{K\times K}.
\end{aligned}
\end{equation}

% 中文：未归一化的预编码器满足V B_i tilde T_i=I_K。其阵元域预编码矩阵的Frobenius范数平方为Q_i=||B_i tilde T_i||_F²=tr(J_i^{-1})。
The unnormalized precoder satisfies $\mathbf V\mathbf B_i\widetilde{\mathbf T}_i=\mathbf I_K$. Its squared Frobenius norm in the antenna domain is $Q_i\triangleq\|\mathbf B_i\widetilde{\mathbf T}_i\|_{\rm F}^2
=\operatorname{tr}(\mathbf J_i^{-1})$.
% 中文：为使各方案的总发射功率均为P_T，我们对预编码矩阵进行如下缩放：
Then, we scale the precoder as
\begin{equation}\label{eq:position-common-scaling}
\displaystyle
\bar{\mathbf W}_i=\sqrt{P_{\rm T}/Q_i}\mathbf B_i\widetilde{\mathbf T}_i.
\end{equation}
% 中文：结合式compact-normalization的单位范数预编码约定，这等价于分配用户功率p_i,k=P_T[J_i^{-1}]_kk/Q_i。因此，用户信噪比与期望和频谱效率为
Under the unit-norm precoding convention in \eqref{eq:compact-normalization}, this is equivalent to allocating $p_{i,k}=P_{\rm T}[\mathbf J_i^{-1}]_{k,k}/Q_i$. The user signal-to-noise ratios (SNRs) and expected {sum SE} are therefore
\begin{equation}\label{eq:position-zf-rate}
\displaystyle
\gamma_{i,k}=\frac{P_{\rm T}|g_k|^2}{\sigma_k^2Q_i},\qquad
\bar R_i=\sum_k\E_{g_k}\{\log_2(1+\gamma_{i,k})\}.
\end{equation}
% 中文：因此，在总发射功率固定时，Q_i越大，各用户的信噪比越低，期望和频谱效率也越低。
Thus, at fixed transmit power, a larger $Q_i$ reduces the SNR of each user and hence the expected {sum SE}.
% 中文：令r和i分别表示参考方案与待比较方案，均取自{ant,exact,sparse}，并定义
Let $r$ and $i$ index the reference and compared designs in $\{\mathrm{ant},\mathrm{exact},\mathrm{sparse}\}$, respectively, and define
\begin{equation}\label{eq:position-loss-factors}
\textstyle
\delta_{r,i}\triangleq 1-\frac{Q_r}{Q_i}=1-
\frac{\|\mathbf B_r\widetilde{\mathbf T}_r\|_{\rm F}^2}
     {\|\mathbf B_i\widetilde{\mathbf T}_i\|_{\rm F}^2},\quad
\psi_{r,k}=\E_{g_k}\!\left\{\frac{\gamma_{r,k}}{1+\gamma_{r,k}}\right\}.
\end{equation}
% 中文：于是gamma_i,k=(1-delta_ri)gamma_r,k且delta_ri<1。正、负delta_ri分别表示信噪比降低、提高。
Then $\gamma_{i,k}=(1-\delta_{r,i})\gamma_{r,k}$ and $\delta_{r,i}<1$. Positive (negative) $\delta_{r,i}$ indicates an SNR decrease (increase).

% 中文：不同空间设计之间的和频谱效率差及其界。
\begin{ppn}[{Unified difference in sum SE across spatial designs}]\label{prop:position-loss}
% 中文：参考方案r与方案i之间的期望和频谱效率差ΔR̄_{r,i}=R̄_r−R̄_i可表示为
{The difference in expected sum SE} between reference design $r$ and design $i$, $\Delta\bar R_{r,i}\triangleq\bar R_r-\bar R_i$, is given by
\begin{equation}\label{eq:position-zf-exact-loss}
\displaystyle
\Delta\bar R_{r,i}=-\sum_k\E_{g_k}\!\Bigl\{
\log_2\!\Bigl(1-
\underbrace{\delta_{r,i}}_{\text{spatial effect}}\,
\underbrace{\frac{\gamma_{r,k}}{1+\gamma_{r,k}}}_{\text{SNR effect}}
\Bigr)\Bigr\},
\end{equation}
% 中文：其上下界为
which satisfies
\begin{equation}\label{eq:position-zf-loss-bound}
\displaystyle
\sum_k\log_2\frac{1}{1\!-\!\delta_{r,i}\psi_{r,k}}
\le\Delta\bar R_{r,i}
\le\sum_k\psi_{r,k}\log_2\frac{1}{1\!-\!\delta_{r,i}}.
\end{equation}
% 中文：特别地，当B_i B_i^dagger V^H=V^H时，有Delta bar R_ant,i=0。
In particular, if $\mathbf B_i\mathbf B_i^\dagger\mathbf V^H=\mathbf V^H$, then $\Delta\bar R_{\mathrm{ant},i}=0$.
\end{ppn}
\begin{proof}
% 中文：证明见附录。
See Appendix~\ref{app:compact-position}.
\end{proof}

% 中文：空间设计通过权值总能量影响归一化后的用户信噪比。
\begin{remark}\label{rem:position-rate-interpretation}
% 中文：空间设计通过改变实现联合ZF所需的权值总能量Q_i，影响归一化后的用户信噪比。较大的Q_i意味着相同总功率下更小的公共缩放系数，从而降低所有用户的信噪比。命题position-loss将这一空间效应与工作SNR分离，表明相同的相对权值能量变化在低SNR下产生较小的和频谱效率绝对差，而在高SNR下，当Q_i不等于Q_r时形成非零的和频谱效率差极限。因此，增加发射功率能够提高和频谱效率，但不能消除由波位合成设计引起的性能损失。
The spatial design affects the normalized user SNRs through the total weight energy $Q_i$. A larger $Q_i$ yields a smaller common scaling factor at the same total power, reducing the SNR of every user. \ppnref{prop:position-loss} separates this spatial effect from the operating SNR. The same relative change in weight energy produces a smaller {absolute difference in sum SE} at low SNR and a nonzero limiting difference at high SNR when $Q_i\ne Q_r$. 
\end{remark}

% 中文：L2稀疏波位波束合成设计。
\subsection{L2 Sparse Position-Beam Synthesis Design}\label{subsec:spatial-approximations}\label{subsec:spatial-kernel}
% 中文：地面波位b的方向通常落在L1码本的固定波束方向之间。我们设计稀疏系数向量c_b，使合成波束b_b=F c_b逼近目标波束v_b^*。c_b的非零元素对应邻近的少量固定波束，其幅度取决于这些波束在DFT网格上相对目标方向的偏移。F中的固定矩阵D由各波位共享，用于补偿这种加权在不同阵元上引入的幅度偏差。
The direction of ground position $b$ generally falls between the fixed beam directions in the L1 codebook. We design the sparse coefficient vector $\mathbf c_b$ so that the synthesized beam $\mathbf b_b=\mathbf F\mathbf c_b$ approximates the target beam $\mathbf v_b^*$. The nonzero entries of $\mathbf c_b$ weight a few neighboring beams according to their offsets from the target on the DFT grid. The fixed matrix $\mathbf D$ in $\mathbf F$, shared by all positions, compensates for the amplitude distortion this weighting introduces across the array.

% 中文：核加权合成系数设计。
\subsubsection{Kernel-Weighted Synthesis Coefficients}\label{subsubsec:spatial-window}
% 中文：波位b的目标方向在DFT网格上的坐标为xi_x,b=M_x d_x mu_b/lambda和xi_y,b=M_y d_y nu_b/lambda。我们以最近网格点为中心选取l×l个波束。沿轴a（x或y），将xi_a,b取整到最近整数k_a,b。对于窗宽l=2m+1≤min(M_x,M_y)，窗口从k_a,b向两侧各延伸m个网格点，所含整数坐标为
The target direction of position $b$ has DFT grid coordinates $\xi_{x,b}=M_xd_x\mu_b/\lambda$ and $\xi_{y,b}=M_yd_y\nu_b/\lambda$. We select an $l\times l$ window of DFT beams centered at the nearest grid point. Along axis $a\in\{x,y\}$, let $k_{a,b}=\lfloor\xi_{a,b}\rceil$ denote the nearest integer to $\xi_{a,b}$. For $l=2m+1\le\min(M_x,M_y)$, the window extends $m$ grid points on either side of $k_{a,b}$, giving the integer coordinates
\begin{equation}\label{eq:kernel-axis-support}
\displaystyle
\widetilde{\mathcal S}_b^a(l)=\{k_{a,b}-m,\ldots,k_{a,b}+m\}.
\end{equation}
% 中文：将所选坐标分别对M_x和M_y取模后，所选码本波束的索引集合S_b(l)⊆mathcal M为
After reducing the selected coordinates modulo $M_x$ and $M_y$, respectively, the index set $\mathcal S_b(l)\subseteq\mathcal M$ of the selected codebook beams is given by
\begin{equation}\label{eq:window-support}
\displaystyle
\mathcal S_b(l)\!=\!\bigl\{1\!+\![u]_{M_x}\!+\!M_x[v]_{M_y}:
u\!\in\!\widetilde{\mathcal S}_b^x(l),\,v\!\in\!\widetilde{\mathcal S}_b^y(l)\bigr\},
\end{equation}
% 中文：其中[z]_n表示z模n在0至n−1范围内的余数。由目标方向可直接确定窗口内的L_b=l²个固定波束。
where $[z]_n$ denotes the remainder of $z$ modulo $n$ in $\{0,\ldots,n-1\}$. The target direction thus determines all $L_b=l^2$ selected beams.

% 中文：为逼近波位b的目标波束v_b^*，我们将每个所选波束的L2权重设计为沿两条DFT轴的复权重之积。沿轴a，网格点相对目标的偏移决定权重幅度，相位则与式steering中的中心化阵列响应相匹配。由此得到未归一化系数向量hat c_b=hat c_b^y⊗hat c_b^x，其中各轴的权重向量为
To approximate the target beam $\mathbf v_b^*$, we form the L2 weight of each selected beam as the product of two complex weights, one per DFT axis. Along each axis, the offset of the grid point from the target determines the magnitude, and we choose the phase to match the centered array response in \eqref{eq:steering}. This gives the unnormalized coefficient vector $\widehat{\mathbf c}_b=\widehat{\mathbf c}_b^{\,y}\otimes\widehat{\mathbf c}_b^{\,x}$, with axis weights $\widehat{\mathbf c}_b^{\,a}\in\mathbb C^{M_a}$ given by
\begin{equation}\label{eq:kernel-axis-coefficients}
\displaystyle
\widehat{\mathbf c}^{\,a}_b
=\sum_{r\in\widetilde{\mathcal S}_b^a(l)}
\psi_{l,\beta}(r-\xi_{a,b})
e^{-\mathrm j\pi(N_a-1)r/M_a}
\mathbf e_{[r]_{M_a}+1}^{(M_a)},
\end{equation}
% 中文：其中e_n^(M_a)为第n个M_a维单位坐标向量。为仅用所选波束逼近离网目标波束，我们采用非均匀FFT（NUFFT）中的半圆指数核。在固定过采样率下，按窗宽选取适当的形状参数时，该核的一维NUFFT混叠误差界随窗宽呈指数衰减。对于偏移δ=r−ξ_{a,b}，权重幅度为
where $\mathbf e_n^{(M_a)}$ is the $n$th coordinate vector in $\mathbb R^{M_a}$. To approximate the off-grid target beam using only the selected beams, we adopt the exponential-of-semicircle kernel from the nonuniform FFT (NUFFT). At a fixed oversampling ratio, its one-dimensional NUFFT aliasing error bound decays exponentially with window width when the shape parameter is chosen accordingly~\cite{Barnett2019FINUFFT,Barnett2021Aliasing}. For an offset $\delta=r-\xi_{a,b}$, the weight magnitude is
\begin{equation}\label{eq:kernel-es}
\displaystyle
\psi_{l,\beta}(\delta)=
\begin{cases}
\textstyle\exp\!\left[\beta\!\left(\sqrt{1-(\frac{2\delta}{l})^2}-1\right)\right],& |\delta|\le l/2,\\
0,&\text{otherwise},
\end{cases}
\end{equation}
% 中文：其中β>0为形状参数。
where $\beta>0$ is the shape parameter.

% 中文：逐阵元幅度补偿。
\subsubsection{Elementwise Amplitude Compensation}
% 中文：沿阵列各轴a，核加权引入随阵元位置变化的幅度因子hat psi_l,beta(omega_a,m)。为更好地逼近目标波束v_b^*，我们以各阵元坐标处核响应的倒数作为该阵元的补偿系数。所得对角矩阵D由所有波位共享，表示为
{Along each array axis $a$, kernel weighting introduces an element-dependent amplitude factor $\widehat\psi_{l,\beta}(\omega_{a,m})$}~\cite{Barnett2019FINUFFT}.
To better approximate the target beam $\mathbf v_b^*$, we compensate each element using the reciprocal of the kernel response at its array coordinate. The resulting diagonal matrix $\mathbf D$ is shared across all positions and is given by
\begin{equation}\label{eq:kernel-compensation}
\displaystyle
\mathbf D=\diag(\mathbf d_y\otimes\mathbf d_x),
\quad [\mathbf d_a]_{m+1}=1/\widehat\psi_{l,\beta}(\omega_{a,m}),
\end{equation}
% 中文：其中a属于{x,y}，omega_a,m=(m-(N_a-1)/2)/M_a，m=0,...,N_a-1，幅度因子由加权函数的傅里叶变换给出
where $a\in\{x,y\}$, $\omega_{a,m}=[m-(N_a-1)/2]/M_a$ for $m=0,\ldots,N_a-1$, and $\widehat\psi_{l,\beta}(\omega)$ is the Fourier transform of the weighting function $\psi_{l,\beta}$~\cite{Barnett2019FINUFFT},
\begin{equation}\label{eq:kernel-fourier}
\displaystyle
\widehat\psi_{l,\beta}(\omega)
=\int_{-l/2}^{l/2}\psi_{l,\beta}(u)e^{\mathrm j2\pi\omega u}\,\mathrm du.
\end{equation}
% 中文：对于beta>0，当两个方向均满足l(N_a-1)<=2M_a时，所有阵元采样值hat psi_l,beta(omega_a,m)均为正，从而上述补偿系数为有限正数。该充分条件可由psi_l,beta的偶对称性及其在[0,l/2]上的单调递减性经分部积分得到。给定阵列、网格、l和beta后，D与波位方向无关，可离线计算并由所有波位共享，无需随卫星运动更新。
For $\beta>0$, the condition $l(N_a-1)\le 2M_a$ for both $a\in\{x,y\}$ ensures $\widehat\psi_{l,\beta}(\omega_{a,m})>0$ at all antenna samples, yielding finite positive compensation coefficients. This sufficient condition follows by integration by parts using the evenness of $\psi_{l,\beta}$ and its monotonic decrease on $[0,l/2]$. For a fixed array, grid, $l$, and $\beta$, $\mathbf D$ is independent of the target direction and can be precomputed without updates under satellite motion. 
% 中文：当$\|\mathbf F\widehat{\mathbf c}_b\|_2>0$时，LaMT架构\eqref{eq:three-layer}中的合成系数与合成后的波束为
{For $\|\mathbf F\widehat{\mathbf c}_b\|_2>0$, the synthesis coefficients $\mathbf c_b$ and synthesized beam $\mathbf b_b$ in the LaMT architecture \eqref{eq:three-layer} are given by}
\begin{equation}\label{eq:kernel-synthesis}
\displaystyle
\mathbf c_b=\frac{\widehat{\mathbf c}_b}{\|\mathbf F\widehat{\mathbf c}_b\|_2},
\ \  \mathbf b_b=\mathbf F\mathbf c_b=\mathbf D\bigl(\mathbf F_{N_y,M_y}\otimes\mathbf F_{N_x,M_x}\bigr)\mathbf c_b.
\end{equation}
% 中文：归一化要求||F hat c_b||_2>0。该波束保留可分离结构b_b=b_b^y⊗b_b^x，其中b_b^a属于C^{N_a}为沿a方向的单位范数一维波束，a属于{x,y}。
The beam retains the separable form $\mathbf b_b=\mathbf b_b^y\otimes\mathbf b_b^x$, where $\mathbf b_b^a\in\mathbb C^{N_a}$ is the unit-norm beam along axis $a\in\{x,y\}$.

\begin{lemma}[Beam Synthesis Error]\label{lem:kernel-synthesis-error}
% 中文：对于式kernel-synthesis的合成，设所有阵元采样处hat psi(omega_a,m)>0且合成向量非零。当两个方向的xi_a,b均不属于Z+1/2时，归一化波束满足以下表达式，其中kappa_b=1/||F hat c_b||_2>0，epsilon_b^a属于C^{N_a}。
For the synthesis in \eqref{eq:kernel-synthesis}, assume $\widehat\psi_{l,\beta}(\omega_{a,m})>0$ at all antenna samples and $\|\mathbf F\widehat{\mathbf c}_b\|_2>0$. If $\xi_{a,b}\notin\mathbb Z+\tfrac12$ for $a\in\{x,y\}$, then
\begin{equation}\label{eq:kernel-error-factorization}
\displaystyle
\mathbf b_b=\kappa_b\bigl[(\mathbf1_{N_y}+\boldsymbol\varepsilon_b^y)
\otimes(\mathbf1_{N_x}+\boldsymbol\varepsilon_b^x)\bigr]\odot\mathbf v_b^*,
\end{equation}
where $\kappa_b=\|\mathbf F\widehat{\mathbf c}_b\|_2^{-1}$, $\odot$ denotes elementwise multiplication, and $\boldsymbol\varepsilon_b^a\in\mathbb C^{N_a}$ has entries
\begin{equation}\label{eq:kernel-aliasing-error}
\displaystyle
[\boldsymbol\varepsilon_b^a]_{m+1}
=\sum_{r\in\mathbb Z\setminus\{0\}}
\frac{\widehat\psi_{l,\beta}(r-\omega_{a,m})}
{\widehat\psi_{l,\beta}(\omega_{a,m})}
e^{-\mathrm j2\pi r\xi_{a,b}},
\end{equation}
% 中文：其中m=0,...,N_a-1，级数按对称部分和的极限理解。
for $m=0,\ldots,N_a-1$, with the series interpreted as the limit of symmetric partial sums.
\end{lemma}
\begin{proof}
% 中文：固定a和m，简记ξ=ξ_{a,b}、ω=ω_{a,m}、ψ=ψ_{l,β}。由于l为奇数且ξ不是半整数，两个端点ξ±l/2均不是整数。由ψ的定义，只有满足|n−ξ|<l/2的整数n才可能给出非零项。将式kernel-axis-coefficients代入矩阵乘积，再对函数u↦ψ(u)exp(j2πuω)应用Poisson求和公式，得到
Fix $a\in\{x,y\}$ and $m$, and write $\xi=\xi_{a,b}$, $\omega=\omega_{a,m}$, and $\psi=\psi_{l,\beta}$. Since $l$ is odd and $\xi\notin\mathbb Z+\tfrac12$, neither endpoint $\xi\pm l/2$ is an integer. By \eqref{eq:kernel-es}, only integers $n$ with $|n-\xi|<l/2$ can contribute. Expanding the product using \eqref{eq:kernel-axis-coefficients} and applying Poisson summation~\cite{Barnett2021Aliasing} to $u\mapsto\psi(u)e^{\mathrm j2\pi u\omega}$ gives $[\mathbf F_{N_a,M_a}\widehat{\mathbf c}_b^{\,a}]_{m+1}=\frac{e^{\mathrm j2\pi\xi\omega}}{\sqrt{N_a}}
\sum_{r\in\mathbb Z}\widehat\psi(r-\omega)e^{-\mathrm j2\pi r\xi}$.
% 中文：两边乘以[d_a]_{m+1}=1/hat ψ(ω)。由于hat ψ为偶函数，和式中r=0的项变为1，其余各项之和由式kernel-aliasing-error给出。因此
Multiply both sides by $[\mathbf d_a]_{m+1}=1/\widehat\psi(\omega)$. Since $\widehat\psi$ is even, the $r=0$ term in the sum becomes $1$, and the remaining terms sum to $[\boldsymbol\varepsilon_b^a]_{m+1}$ by \eqref{eq:kernel-aliasing-error}. Thus $[\diag(\mathbf d_a)\mathbf F_{N_a,M_a}\widehat{\mathbf c}_b^{\,a}]_{m+1}
=\frac{e^{\mathrm j2\pi\xi\omega}}{\sqrt{N_a}}
 \bigl(1+[\boldsymbol\varepsilon_b^a]_{m+1}\bigr)$.
% 中文：对y、x两轴的一维向量按此顺序取克罗内克积。两个指数因子乘以1/√(N_y N_x)构成v_b^*的对应元素。再乘以κ_b，即得式kernel-error-factorization。
Take the Kronecker product in the order $y,x$. The exponential factors divided by $\sqrt{N_yN_x}$ give the corresponding entry of $\mathbf v_b^*$. Multiplication by $\kappa_b$ gives \eqref{eq:kernel-error-factorization}.
\end{proof}
% 中文：矩阵D消除核加权引入的幅度因子hat psi(omega_a,m)，剩余误差由epsilon_b^a描述。在式kernel-aliasing-error中，核频谱比值决定各混叠项的幅度，而目标坐标xi_a,b决定其相位。增大过采样网格尺寸M_a会缩小omega_a,m的取值范围，配合核参数设计可减小混叠误差。对于固定的网格和核，xi_a,b增加整数时，所有指数因子exp(-j2pi r xi_a,b)均保持不变。因此，误差因子仅取决于目标相对于网格的偏移，而不取决于所在的网格区间。
{The matrix $\mathbf D$ removes the amplitude factor $\widehat\psi_{l,\beta}(\omega_{a,m})$ introduced by kernel weighting, leaving the residual error $\boldsymbol\varepsilon_b^a$. In \eqref{eq:kernel-aliasing-error}, the kernel spectrum ratios determine the amplitudes of the aliasing terms, while the coordinate $\xi_{a,b}$ determines their phases. Increasing the oversampled grid size $M_a$ narrows the range of $\omega_{a,m}$ and, together with kernel parameter design, can reduce the aliasing error. For a fixed grid and kernel, integer shifts in $\xi_{a,b}$ leave exponential factors $e^{-\mathrm j2\pi r\xi_{a,b}}$ unchanged. Thus, the error factor depends only on the target's offset relative to the grid, not on the grid interval containing it.}

% 中文：基于投影的合成系数。
\subsubsection{Projection-Based Synthesis Coefficients}\label{subsubsec:projection-special-case}
% 中文：为与核加权合成作比较，我们采用基于投影的稀疏波束合成，其系数由标准DFT码本上的正交投影得到，即两轴均取M_a=N_a且D=I_N。对于式window-support选中的波束，将目标波束投影到这些波束张成的子空间并归一化，即可得到该子空间内与目标波束欧氏距离最小的单位范数波束。若投影非零，对应的L2系数为
For comparison with kernel-weighted synthesis, we use projection-based sparse beam synthesis, with coefficients obtained by orthogonal projection on the standard DFT codebook ($M_a=N_a$ for $a\in\{x,y\}$ and $\mathbf D=\mathbf I_N$). Within the span of the beams selected by \eqref{eq:window-support}, the normalized projection gives the unit-norm beam closest to $\mathbf v_b^*$ in Euclidean distance. For a nonzero projection, the corresponding L2 coefficients are
\begin{equation}\label{eq:synthesis}
\displaystyle
\mathbf c_b=\frac{\boldsymbol\Pi_{\mathcal S_b}\mathbf F_N^H\mathbf v_b^*}
{\|\boldsymbol\Pi_{\mathcal S_b}\mathbf F_N^H\mathbf v_b^*\|_2},
\end{equation}
% 中文：其中对角矩阵Pi_Sb仅保留索引属于S_b的DFT系数。
where the diagonal matrix $\boldsymbol\Pi_{\mathcal S_b}$ retains only the DFT coefficients indexed by $\mathcal S_b$.

% 中文：L3分组预编码设计。
\subsection{L3 Groupwise Precoder Design}\label{subsec:spatial-groupwise}\label{subsubsec:local-rate-cost}
% 中文：对组g，未归一化的L3预编码矩阵将B_g中的L2波束组合起来，为U_g中的每个用户传输一个数据流。如图(b)所示，矩阵E_g=V_Ig B_g的维度为k_g×b_g，行对应用户，列对应分配给该组的波束，每个元素为相应的用户对该波束的响应。V_Ig=[V]_Ig,:的各行按服务用户在前、G_g中的保护用户在后排列。分组ZF约束为
For group $g$, the unnormalized L3 precoder $\widetilde{\mathbf T}_g$ combines the L2 beams in $\mathbf B_g$ to transmit one stream to each user in $\mathcal U_g$. As illustrated in Fig.~\ref{fig:group-design-illustration}(b), each entry of the $k_g\times b_g$ matrix $\mathbf E_g=\mathbf V_{\mathcal I_g}\mathbf B_g$ gives the response of one user (row) to one assigned beam (column). We order the rows of $\mathbf V_{\mathcal I_g}=[\mathbf V]_{\mathcal I_g,:}$ with the served users first and the protected users in $\mathcal G_g$ last. The groupwise ZF constraint is
\begin{equation}\label{eq:local-zf-constraints}
\mathbf E_g\widetilde{\mathbf T}_g=\mathbf S_g,\qquad
\mathbf S_g=\begin{bmatrix}\mathbf I_{s_g}\\\mathbf0\end{bmatrix}
\in\mathbb C^{k_g\times s_g}.
\end{equation}
% 中文：S_g规定每个数据流在其目标用户处的响应为一，在I_g的其余用户处为零。
For each stream, $\mathbf S_g$ specifies unit response at its intended user and zero response at all other users in $\mathcal I_g$.

% 中文：分组ZF的可行性。
\begin{lemma}[Feasibility of Groupwise ZF]\label{lem:group-response-feasibility}
% 中文：目标响应约束local-zf-constraints可行当且仅当S_g的列空间包含于E_g的列空间。特别地，rank(E_g)=k_g时，该约束可行，而此满行秩条件要求b_g>=k_g。
The target-response constraint \eqref{eq:local-zf-constraints} is feasible if and only if $\range(\mathbf S_g)\subseteq\range(\mathbf E_g)$. In particular, it is feasible whenever $\rank(\mathbf E_g)=k_g$, which requires $b_g\ge k_g$.
\end{lemma}
\begin{proof}
% 中文：逐列考察式local-zf-constraints即得结论，故略去证明。
The proof is omitted.
\end{proof}

% 中文：假设B_g满列秩，令G_g=B_g^H B_g、J_g=E_g G_g^{-1} E_g^H。对于迫零（ZF）和正则化迫零（RZF），未归一化分组预编码矩阵为
Assume that $\mathbf B_g$ has full column rank and define $\mathbf G_g=\mathbf B_g^H\mathbf B_g\in\mathbb C^{b_g\times b_g}$ and $\mathbf J_g=\mathbf E_g\mathbf G_g^{-1}\mathbf E_g^H\in\mathbb C^{k_g\times k_g}$. For ZF and regularized ZF (RZF), the unnormalized groupwise precoder for group $g$ is
\begin{numcases}{\widetilde{\mathbf T}_g=\mathbf G_g^{-1}\mathbf E_g^H}
\mathbf J_g^{-1}\mathbf S_g, & $\alpha_g=0$,\label{eq:local-zf-design}\\[2pt]
(\mathbf J_g+\alpha_g\mathbf I_{k_g})^{-1}\mathbf S_g, & $\alpha_g>0$.\label{eq:local-rzf-design}
\end{numcases}
% 中文：当E_g满行秩时，第一种解为分组ZF（gZF），在满足式local-zf-constraints的条件下使阵元域权值能量最小。第二种解为分组RZF（gRZF），最小化响应误差平方与α_g倍阵元域权值能量之和。
With $\mathbf E_g$ of full row rank, the first case gives the groupwise ZF (gZF) solution of minimum antenna-domain weight energy subject to \eqref{eq:local-zf-constraints}. The second gives groupwise RZF (gRZF) by minimizing the squared response error plus $\alpha_g$ times that energy~\cite{Joham2005Linear}.

% 中文：实数域分组预编码。
\begin{lemma}[Real-Valued Groupwise Precoding]\label{lem:temporal-real-inner}
% 中文：对于式kernel-synthesis合成的每个波束b，轴a上第m个阵元的系数为b^a_{b,m}（从零编号），镜像阵元的系数互为共轭。
For each beam $b$ synthesized by \eqref{eq:kernel-synthesis}, the coefficients $b^a_{b,m}=[\mathbf b_b^a]_{m+1}$ satisfy
\[
b^a_{b,N_a-1-m}=(b^a_{b,m})^*,\qquad
0\le m<N_a,\quad a\in\{x,y\}.
\]
% 中文：设k为I_g中第u个用户，b和b'为B_g中第v和第w个波位，v^a_k,m为式steering中用户沿轴a的阵元m上的导向系数。E_g和G_g具有以下半阵列等价表达。
Let $k$ be user $u$ in $\mathcal I_g$, and let $b,b'$ be positions $v,w$ in $\mathcal B_g$, respectively. With $v^a_{k,m}$ denoting the steering coefficient from \eqref{eq:steering} at element $m$ on axis $a$, the entries of $\mathbf E_g$ and $\mathbf G_g$ admit the half-array expressions
\begin{equation}\label{eq:design-separable-matrices}
\displaystyle
\begin{aligned}
[\mathbf E_g]_{u,v}
 &
 \textstyle=\prod_{a\in\{x,y\}}\sum_{m=0}^{\lceil N_a/2\rceil-1}
 w_{a,m}\Re\!\left(v^a_{k,m}b^a_{b,m}\right),\\
{}[\mathbf G_g]_{v,w}
 &
 \textstyle=\prod_{a\in\{x,y\}}\sum_{m=0}^{\lceil N_a/2\rceil-1}
 w_{a,m}\Re\!\left((b^a_{b,m})^*b^a_{b',m}\right),
\end{aligned}
\end{equation}
% 中文：当 $N_a$ 为奇数时，满足 $2m=N_a-1$ 的中心项未配对，其权重为 1。其余项的权重为 2。
where $w_{a,m}=1$ {for the unpaired middle index} $2m=N_a-1$ {when $N_a$ is odd,} and $w_{a,m}=2$ otherwise.
\end{lemma}
\begin{proof}
% 中文：将核合成系数代入轴向DFT，阵元m上的每个网格分量均由实核权重与中心参考相位相乘得到。
Substituting the kernel coefficients in \eqref{eq:kernel-axis-coefficients} into the DFT in \eqref{eq:architecture-dft-entries} gives $[\mathbf F_{N_a,M_a}\widehat{\mathbf c}_b^{\,a}]_{m+1}
=\frac{1}{\sqrt{N_a}}\!
\sum_{r\in\widetilde{\mathcal S}_b^a(l)}
\psi_{l,\beta}(r-\xi_{a,b})\,e^{\mathrm j2\pi r\omega_{a,m}}$.
% 中文：由于 $\psi_{l,\beta}$ 为实值函数，且 $\omega_{a,N_a-1-m}=-\omega_{a,m}$，向量 $\mathbf F_{N_a,M_a}\widehat{\mathbf c}_b^{\,a}$ 在镜像下标处的两个元素互为复共轭。核的傅里叶变换为实偶函数，镜像阵元获得相同的实补偿，补偿和归一化均保持共轭对称。用户导向系数也具有这一对称性。在E_g或G_g的各轴求和中，每对镜像阵元的贡献为z+z*=2Re(z)。若 $N_a$ 为奇数，中间一项为实数，单独计入求和。由导向矢量和合成波束的可分离性，将两个轴的和相乘即得式design-separable-matrices。
Since $\psi_{l,\beta}$ is real and $\omega_{a,N_a-1-m}=-\omega_{a,m}$, the entries of $\mathbf F_{N_a,M_a}\widehat{\mathbf c}_b^{\,a}$ at mirrored indices are complex conjugates. The real, even transform $\widehat\psi_{l,\beta}$ gives both elements the same compensation factor in \eqref{eq:kernel-compensation}, so compensation and normalization preserve this symmetry. The steering coefficients in \eqref{eq:steering} have the same symmetry. Thus, in each axis sum for $\mathbf E_g$ or $\mathbf G_g$, a mirrored pair contributes $z+z^*=2\Re(z)$. If $N_a$ is odd, the unpaired middle term is real and is counted once. The separability of the steering vectors and synthesized beams then gives \eqref{eq:design-separable-matrices}.
\end{proof}

% 中文：每个波束沿轴a只需计算ceil(N_a/2)个系数，即可精确构造E_g和G_g。由于E_g、G_g和S_g均为实矩阵，gZF和gRZF的L3预编码矩阵均可在实数域求解。
Along each axis $a$, only $\lceil N_a/2\rceil$ coefficients per beam are needed to form $\mathbf E_g$ and $\mathbf G_g$. Then, the L3 precoder can be computed in real arithmetic for both gZF and gRZF.

% 中文译文：静态LaMT设计算法。
\subsection{Static LaMT Design Algorithm}\label{subsec:spatial-scaling}
% 中文：基于前述稀疏波束合成与分组预编码结果，提出静态LaMT设计算法，流程见算法compact。
Based on the preceding results on sparse beam synthesis and groupwise precoding, we propose a static LaMT design algorithm, summarized in \algref{alg:compact}.

% 中文译文：用户分组与波位波束选择。
\subsubsection{User Grouping and Position-Beam Selection}\label{subsubsec:spatial-config}
% 中文：本步骤从全部用户方向及预设波位方向构造服务用户集合U_g、保护用户集合G_g和各组所选波位波束的索引集合B_g。
This step constructs the served-user sets $\mathcal U_g$, protected-user sets $\mathcal G_g$, and index sets $\mathcal B_g$ of the position beams selected for each group from the user and prescribed ground-position directions.
% 中文：为管理方向相近用户之间的干扰并控制计算规模，我们从包含所有用户K的单组开始，递归划分服务用户集合。对人数超过s_max的组，沿方向余弦mu_k或nu_k中跨度较大的坐标排序，并按人数尽量均分，直至每组U_g包含至多s_max名用户。
To {manage} interference among users with nearby directions while limiting the computational scale, we recursively partition the users, starting with ${\mathcal K}$ as one group. Each group with more than $s_{\max}$ users is sorted along the direction-cosine coordinate, $\mu_k$ or $\nu_k$, with the larger range and split as evenly as possible by user count, until every group $\mathcal U_g$ contains at most $s_{\max}$ users.

% 中文：对每组g，按式direction中方向向量之间的欧氏距离，选取距任一服务用户最近的h名组外用户作为保护用户G_g。随后，从全部波位中选取距服务与保护用户集合I_g=U_g并G_g最近的b_g个波位，构成B_g，其中k_g<=b_g<=B。两次选择均以候选对象到相应用户集合的最小距离排序，距离相同时按索引排序，候选数量不足时全部保留。
For each group $g$, we select the $h$ outside users nearest to any served user as the protected set $\mathcal G_g$, using Euclidean distances between the direction vectors in \eqref{eq:direction}. We then select the $b_g$ positions nearest to the served and protected users $\mathcal I_g=\mathcal U_g\cup\mathcal G_g$ from all positions to form $\mathcal B_g$, where $k_g\le b_g\le B$. Both selections rank candidates by their minimum distance to the corresponding user set, breaking ties by index and retaining all candidates if fewer are available.

% 中文：第二层稀疏波位波束合成。
\subsubsection{L2 Sparse Position-Beam Synthesis}\label{subsubsec:spatial-second}
% 中文：给定网格尺寸、窗宽l和核参数β，按式kernel-compensation预计算各波位共享的补偿矩阵D。对每个波位b，按IV-B节的合成方法得到C的第b列c_b。由同一组核系数得到单位范数的轴向波束，用于构造L3预编码所需的E_g和G_g。
Given the grid sizes, window width $l$, and kernel parameter $\beta$, we precompute the shared compensation matrix $\mathbf D$ using \eqref{eq:kernel-compensation}. For each position $b$, the synthesis procedure in Section~\ref{subsec:spatial-kernel} yields column $\mathbf c_b$ of $\mathbf C$. The same kernel coefficients give the unit-norm axis beams used to form $\mathbf E_g$ and $\mathbf G_g$ for L3 precoding,
\begin{equation}\label{eq:design-axis-beams}
\displaystyle
\mathbf b_b^a=
\frac{\diag(\mathbf d_a)\mathbf F_{N_a,M_a}\widehat{\mathbf c}_b^{\,a}}
{\|\diag(\mathbf d_a)\mathbf F_{N_a,M_a}\widehat{\mathbf c}_b^{\,a}\|_2},
\quad a\in\{x,y\}.
\end{equation}
% 中文：由引理~\ref{lem:temporal-real-inner}中的共轭对称性，每个轴向波束只需计算前ceil(N_a/2)个元素。
By the conjugate symmetry in \lmref{lem:temporal-real-inner}, only the first $\lceil N_a/2\rceil$ entries of each $\mathbf b_b^a$ need to be computed.

% 中文：第三层分组预编码。
\subsubsection{L3 Groupwise Precoding}\label{subsubsec:spatial-third}
% 中文：对每组 $g$，按 \eqref{eq:design-separable-matrices} 构造实矩阵 $\mathbf E_g$ 和 $\mathbf G_g$，再用实数运算求解 $\widetilde{\mathbf T}_g$，其中 gZF 和 gRZF 分别采用 \eqref{eq:local-zf-design} 和 \eqref{eq:local-rzf-design}。
For each group $g$, we form the real matrices $\mathbf E_g$ and $\mathbf G_g$ using \eqref{eq:design-separable-matrices} and compute $\widetilde{\mathbf T}_g$ in real arithmetic using \eqref{eq:local-zf-design} for gZF or \eqref{eq:local-rzf-design} for gRZF.
% 中文：对组g中第j个服务用户k，其未归一化阵元域预编码向量的范数平方为q_{g,j}，可由第三层预编码矩阵的第j列和G_g计算。将该列除以sqrt(q_{g,j})，并按q_{g,j}占所有列能量之和的比例分配总发射功率，即可实现式position-common-scaling的统一缩放。
For the $j$th served user $k$ in group $g$, the unnormalized antenna-domain precoding vector has squared norm $q_{g,j}=\|\mathbf B_g\widetilde{\mathbf t}_{g,j}\|_2^2=\widetilde{\mathbf t}_{g,j}^H\mathbf G_g\widetilde{\mathbf t}_{g,j}$, where $\widetilde{\mathbf t}_{g,j}$ is column $j$ of $\widetilde{\mathbf T}_g$. We divide this column by $\sqrt{q_{g,j}}$ and allocate power $p_k=P_{\rm T}q_{g,j}/\sum_{g',j'}q_{g',j'}$. Across all groups, this implements the common scaling in \eqref{eq:position-common-scaling}.

\begin{algorithm}[!t]
\footnotesize
\renewcommand{\algorithmicrequire}{\textbf{Input:}}
\renewcommand{\algorithmicensure}{\textbf{Output:}}
% 中文：静态LaMT设计与发送。
\caption{Static LaMT Design and Transmission}\label{alg:compact}
\begin{algorithmic}[1]
\setlength{\lamtalgwidth}{\linewidth}
% 中文：输入用户和波位方向、总功率、设计参数、正则化参数及数据向量s；输出第二层、第三层矩阵、流功率、分解形式的阵元域预编码矩阵W及发送向量x。
\REQUIRE User directions $\{\boldsymbol\theta_k\}_{k\in{\mathcal K}}$ and position directions $\{\boldsymbol\theta_b\}_{b\in\mathcal B}$, $P_{\rm T}$, $(l,s_{\max},h,\{b_g\})$, $\{\alpha_g\}$, $(M_x,M_y,\beta)$, data vectors $\mathbf s$.
\ENSURE $\mathbf C$, $\mathbf T$, $\mathbf p$, $\mathbf W=\mathbf F\mathbf C\mathbf T$, and transmit vectors $\mathbf x$.
% 中文：浅红、浅黄、浅蓝底色分别标识L1、L2、L3，底色宽度不随文字缩进变化。L1使用预先固定的矩阵F，不计为每次设计的求解步骤。
\lamtalgregionstart{lamtLoneAccent}{L1}
\item[] \lamtalgshade{lamtLone}{Precompute $\mathbf D$ by \eqref{eq:kernel-compensation} and fix $\mathbf F$ by \eqref{eq:architecture-dft-codebook}.}
% 中文：按IV-B的选束与系数构造计算各波位的稀疏合成矩阵，并按共轭对称性仅计算各轴波束的前半部分（奇数阵元时含中心阵元）。
\lamtalgregionend
\lamtalgregionstart{lamtLtwoAccent}{L2}
\STATE \lamtalgshade{lamtLtwo}{\algorithmicfor\ $b\in\mathcal B$ \textbf{in parallel} \algorithmicdo}\label{ln:static-synthesis}
\begin{ALC@g}
\STATE \lamtalgshade{lamtLtwo}{Select $\mathcal S_b$ by \eqref{eq:window-support} and form column $\mathbf c_b$ of $\mathbf C$ by \eqref{eq:kernel-axis-coefficients} and \eqref{eq:kernel-synthesis}.}\label{ln:static-support}
\STATE \lamtalgshade{lamtLtwo}{Compute $b^a_{b,m}$ by \eqref{eq:design-axis-beams} for $a\in\{x,y\}$ and $0\le m<N_a/2$.}\label{ln:static-axis-beams}
\end{ALC@g}
\STATE \lamtalgshade{lamtLtwo}{\algorithmicendfor}
% 中文：构造用户分组、保护集合与波束分配。
\lamtalgregionend
\lamtalgregionstart{lamtLthreeAccent}{L3}
\STATE \lamtalgshade{lamtLthree}{Construct $\{\mathcal U_g\}$ and $\mathcal G_g,\mathcal I_g,\mathcal B_g$ following Section~\ref{subsubsec:spatial-config}.}
\STATE \lamtalgshade{lamtLthree}{\algorithmicfor\ $g\in\mathcal G$ \textbf{in parallel} \algorithmicdo}
\begin{ALC@g}
% 中文：构造组g的实矩阵E_g和G_g。
\STATE \lamtalgshade{lamtLthree}{Form the real matrices $\mathbf E_g,\mathbf G_g$ by \eqref{eq:design-separable-matrices}.}\label{ln:static-matrices}
% 中文：用当前E_g和G_g构造J_g，设置目标响应S_g，再按正则化参数选择对应公式，以实数运算计算未归一化权值。
\STATE \lamtalgshade{lamtLthree}{Form $\mathbf J_g=\mathbf E_g\mathbf G_g^{-1}\mathbf E_g^H$ and $\mathbf S_g=[\mathbf I_{s_g};\mathbf0]$}\label{ln:static-response-gram}
\STATE \lamtalgshade{lamtLthree}{Compute $\widetilde{\mathbf T}_g$ in real arithmetic using \eqref{eq:local-zf-design} or \eqref{eq:local-rzf-design}}\label{ln:static-weights}
\end{ALC@g}
\STATE \lamtalgshade{lamtLthree}{\algorithmicendfor}
% 中文：计算辅助量q_g,j并进行统一功率分配。
\STATE \lamtalgshade{lamtLthree}{$q_{g,j}=\widetilde{\mathbf t}_{g,j}^H\mathbf G_g\widetilde{\mathbf t}_{g,j}$, $\forall g,j$; $Q=\sum_g\sum_{j=1}^{s_g}q_{g,j}$.}\label{ln:static-energy}
\STATE \lamtalgshade{lamtLthree}{$\mathbf t_{g,j}=\widetilde{\mathbf t}_{g,j}/\sqrt{q_{g,j}}$, $p_k=P_{\rm T}q_{g,j}/Q$, with $k$ the $j$th user in $\mathcal U_g$.}\label{ln:static-normalize}
% 中文：将归一化后的T_g填入T中对应于该组波位和服务用户的子块，其余元素置零。
\STATE \lamtalgshade{lamtLthree}{Set $[\mathbf T]_{\mathcal B_g,\mathcal U_g}=\mathbf T_g$ for all $g$, with zeros elsewhere.}\label{ln:static-assembly}
% 中文：以三级分解形式给出阵元域预编码矩阵W，逐符号实现无需显式构造其稠密矩阵。
\lamtalgregionend
\STATE Represent $\mathbf W=\mathbf F\mathbf C\mathbf T$ in factored form.
% 中文：每个数据向量依次通过第三层预编码与功率分配、第二层稀疏合成和第一层共享二维IFFT。
\item[] \smash{\rlap{\rule[\dimexpr\baselineskip/2+\ht\strutbox/2-\dp\strutbox/2\relax]{\linewidth}{.3pt}}}\textbf{Per-symbol transmission:}
\FOR{each data vector $\mathbf s=[s_1,\ldots,s_K]^T$}
\lamtalgregionstart{lamtLthreeAccent}{L3}
\STATE \lamtalgshade{lamtLthree}{$\mathbf x^{(3)}=\mathbf T\diag(\sqrt{p_1},\ldots,\sqrt{p_K})\mathbf s$.}\label{ln:static-symbol-start}
\lamtalgregionend
\lamtalgregionstart{lamtLtwoAccent}{L2}
\STATE \lamtalgshade{lamtLtwo}{$\mathbf x^{(2)}=\mathbf C\mathbf x^{(3)}$.}
\lamtalgregionend
\lamtalgregionstart{lamtLoneAccent}{L1}
% 中文：用共享二维IFFT计算阵元发射向量。
\STATE \lamtalgshade{lamtLone}{Compute $\mathbf x=\mathbf F\mathbf x^{(2)}$ using the shared 2-D IFFT.}\label{ln:static-symbol-end}
\lamtalgregionend
\ENDFOR
\end{algorithmic}
\end{algorithm}

% 中文译文：计算成本与更新。
\subsubsection{Computational Cost}\label{subsubsec:spatial-cost}
% 中文：令L=l²、N_Sigma=N_x+N_y，C_cfg为用户分组、保护用户与波位选择的开销。不计固定矩阵的离线预计算，生成C和一维波束分别需要O(BL)和O(BN_{\Sigma}l)运算。式design-separable-matrices使各组E_g和G_g的计算量分别为O(N_{\Sigma}k_g b_g)和O(N_{\Sigma}b_g²)。由于s_g<=k_g<=b_g，加上L3求解与归一化，总设计复杂度为
Let $L=l^2$, $N_{\Sigma}=N_x+N_y$, and let $C_{\rm cfg}$ denote the cost of user grouping, protected-user selection, and position-beam selection. Excluding offline precomputation of fixed matrices, forming $\mathbf C$ and the axis beams costs $O(BL)$ and $O(BN_{\Sigma}l)$, respectively. Equation~\eqref{eq:design-separable-matrices} gives costs of $O(N_{\Sigma}k_gb_g)$ and $O(N_{\Sigma}b_g^2)$ for $\mathbf E_g$ and $\mathbf G_g$ in each group. With $s_g\le k_g\le b_g$, including the L3 solves and normalization yields
\begin{equation}\label{eq:precoder-design-cost}
\textstyle C_{\rm pre}^{\rm LaMT}=O\bigl(C_{\rm cfg}+B[L+N_{\Sigma}l]+\sum_g b_g^2(N_{\Sigma}+b_g)\bigr).
\end{equation}
% 中文：逐符号复杂度为下式，四项依次对应共享IFFT、阵元补偿、稀疏合成与分组预编码。
The per-symbol complexity is
\begin{equation}\label{eq:symbol-processing-cost}
\displaystyle
\textstyle C_{\rm sym}^{\rm LaMT}=O(M\log_2M+N+BL+\sum_{g\in\mathcal G}b_gs_g).
\end{equation}
The four terms account for the shared IFFT, elementwise compensation, sparse synthesis, and groupwise precoding, respectively.
% 中文：阵元域ZF和RZF的预编码设计需要 $O(NK^2+K^3)$ 次运算，逐符号处理需要 $O(NK)$ 次运算。LaMT的设计复杂度中，三次项为 $\sum_g b_g^3$，其中 $b_g$ 为分配给组 $g$ 的波位波束数。
Antenna-domain ZF and RZF require $O(NK^2+K^3)$ for precoder design and $O(NK)$ per symbol, while the cubic term in the LaMT design cost scales as $\sum_g b_g^3$.

% 中文：时间设计准则。
\section{Temporal Design of LaMT Architecture}\label{sec:temporal}
% 中文：我们刻画卫星运动下 LaMT 的时间设计对传输性能的影响。我们提出 L3 预编码复用中的响应修正（RC）方法，结合 L2 波束跟踪，形成多时间尺度的动态 LaMT 算法。
We characterize how the temporal design of LaMT affects transmission performance under satellite motion. We develop a response correction (RC) method for L3 precoder reuse and combine it with L2 beam tracking to obtain a dynamic LaMT algorithm with multi-timescale updates.

% 中文：时间性能刻画。
\subsection{Temporal Performance Characterization}\label{subsec:temporal-common}
% 中文：随着L2跟踪地面波位，用户响应的变化可能削弱原有L3权值的干扰抑制效果。在相同的L2跟踪波束B(t_1)上，方案r按式position-joint-zf重算联合ZF权值tilde T_r，而方案i复用t_0<t_1时刻计算的权值tilde T_i。令Rbar_r和Rbar_i分别表示两种方案在t_1时刻的期望和频谱效率。
As L2 tracks the ground positions, changes in the user responses may impair interference cancellation by the stored L3 weights. On the same L2 tracking beams $\mathbf B(t_1)$, design $r$ recomputes the joint ZF weights $\widetilde{\mathbf T}_r$ via \eqref{eq:position-joint-zf}, whereas design $i$ reuses the weights $\widetilde{\mathbf T}_i$ computed at $t_0<t_1$. Let $\bar R_r$ and $\bar R_i$ denote their respective expected sum SE at $t_1$.
% 中文：对m∈{0,1}，定义e_m,k=v_k(t_m)^T B(t_m)∈C^{1×B}；对d∈{r,i}，定义rho_d,k=P_T|g_k(t_1)|²/(sigma_k²||B(t_1)tilde T_d||_F²)。参考方案的信噪比为rho_r,k。复用权值时，对于任意a_k∈C，有用信噪比s_i,k和干噪比I_i,k满足
Define $\mathbf e_{m,k}=\mathbf v_k(t_m)^T\mathbf B(t_m)\in\mathbb C^{1\times B}$ for $m\in\{0,1\}$ and $\rho_{d,k}=P_{\rm T}|g_k(t_1)|^2/(\sigma_k^2\|\mathbf B(t_1)\widetilde{\mathbf T}_d\|_{\rm F}^2)$ for $d\in\{r,i\}$. The reference SNR is $\rho_{r,k}$. With reused weights, the desired signal-to-noise ratio $s_{i,k}$ and interference-to-noise ratio $I_{i,k}$ satisfy, for any $a_k\in\mathbb C$,
\begin{equation}\label{eq:temporal-reuse-powers}
\displaystyle
\begin{aligned}
s_{i,k}&=\rho_{i,k}
 \big|\mathbf e_{1,k}\widetilde{\mathbf t}_{i,k}\big|^2,\\
I_{i,k}&=\rho_{i,k}
 \big\|(\mathbf e_{1,k}-a_k\mathbf e_{0,k})
             \widetilde{\mathbf T}_{i,-k}\big\|_2^2,
\end{aligned}
\end{equation}
% 中文：其中tilde t_i,k为复用预编码的第k列，tilde T_i,-k包含其余列。由于 $\mathbf e_{0,k}\widetilde{\mathbf T}_{i,-k}=\mathbf0$，从当前响应 $\mathbf e_{1,k}$ 中减去 $a_k\mathbf e_{0,k}$ 不影响干噪比 $I_{i,k}$。
where $\widetilde{\mathbf t}_{i,k}$ is column $k$ of the reused precoder and $\widetilde{\mathbf T}_{i,-k}$ contains its other columns. {Subtracting $a_k\mathbf e_{0,k}$ from $\mathbf e_{1,k}$ leaves $I_{i,k}$ unchanged because} $\mathbf e_{0,k}\widetilde{\mathbf T}_{i,-k}=\mathbf0$.

\begin{ppn}[{Sum SE difference under L3 reuse}]\label{prop:temporal-gain-and-cancellation}
% 中文：两种方案之差Delta Rbar_r,i=Rbar_r-Rbar_i可表示为
The difference $\Delta\bar R_{r,i}\triangleq\bar R_r-\bar R_i$ is given by
\begin{equation}\label{eq:temporal-rate-gain-and-cancellation}
\displaystyle
\begin{aligned}
\Delta\bar R_{r,i}
 &=\underbrace{\sum_k\E_{g_k}\!\left\{
 \log_2\frac{1+\rho_{r,k}}{1+s_{i,k}}\right\}}_{\text{Desired signal part}}\\
 &\quad+\underbrace{\sum_k\E_{g_k}\!\left\{
 \log_2\frac{1}{1-z(s_{i,k})z(I_{i,k})}\right\}}_{\text{Interference part}},
\end{aligned}
\end{equation}
% 中文：其中 $z(x)=x/(1+x)$。
where $z(x)=x/(1+x)$.
\end{ppn}
\begin{proof}
% 中文：对用户k，两种方案的SE差为log_2[(1+rho_{r,k})(1+I_{i,k})/(1+s_{i,k}+I_{i,k})]。由1-z(s)z(I)=(1+s+I)/[(1+s)(1+I)]，该差可拆为log_2[(1+rho_{r,k})/(1+s_{i,k})]-log_2[1-z(s_{i,k})z(I_{i,k})]。对衰落取期望并对用户求和，即得结论。
For user $k$, the SE difference is $\log_2[(1+\rho_{r,k})(1+I_{i,k})/(1+s_{i,k}+I_{i,k})]$. Using $1-z(s)z(I)=(1+s+I)/[(1+s)(1+I)]$, this becomes $\log_2[(1+\rho_{r,k})/(1+s_{i,k})]-\log_2[1-z(s_{i,k})z(I_{i,k})]$. Taking expectations over fading and summing over users yields the result.
\end{proof}
% 中文：复用原有 L3 权值时，传输性能取决于当前 L2 波束矩阵 $\mathbf B(t_1)$ 与原有 L3 预编码矩阵 $\widetilde{\mathbf T}_i$ 的匹配情况。对用户 $k$，这种匹配既影响有用信号的增益，也影响其他数据流能否继续在该用户处相消。图12量化了这两项对和频谱效率差的贡献。
With L3 weight reuse, transmission performance depends on how well the stored L3 precoder $\widetilde{\mathbf T}_i$ matches the current L2 beam matrix $\mathbf B(t_1)$. For user $k$, this match affects both the desired signal gain and the extent to which interference from each other stream is still canceled at that user. Fig.~\ref{fig:temporal-reuse-validation} quantifies both contributions to {the difference in sum SE}.

% 中文：L3预编码复用下的响应修正。
\vspace{-3mm}
\subsection{Response Correction under L3 Precoder Reuse}\label{subsec:temporal-one-step}
% 中文：在两次完整 L3 更新之间，我们可以修正原有预编码权值，以尽量恢复各数据流在组内服务用户处的响应。设 $t_0$ 为最近一次完整 L3 更新时刻，$\Delta_3$ 为L3重算周期。对于 $t_0\le t<t_0+\Delta_3$，当前波束与原有未归一化预编码矩阵 $\widetilde{\mathbf T}_g(t_0)$ 在组内 $s_g$ 个服务用户处产生的响应为
Between full L3 updates, we can correct the stored precoding weights to bring the response of each stream at the served users in its group closer to its value at the last full update. Let $t_0$ denote the time of that update and $\Delta_3$ the L3 recomputation period. For $t_0\le t<t_0+\Delta_3$, the current beams and the stored unnormalized precoder $\widetilde{\mathbf T}_g(t_0)$ yield the response matrix
\begin{equation}\label{eq:temporal-served-response}
\widetilde{\mathbf H}_g(t)=
 \bigl[\mathbf E_g(t)\widetilde{\mathbf T}_g(t_0)\bigr]_{1:s_g,:}\in\mathbb C^{s_g\times s_g}.
\end{equation}
% 中文：对角元素给出各服务用户的有用信号响应，非对角元素给出组内其他数据流在该用户处的响应。我们在原有预编码矩阵右侧乘以修正矩阵 $\mathbf X_g$，以 $t_0$ 时的响应为恢复目标，即
For the $s_g$ served users in group $g$, the diagonal entries give the desired-stream responses, and the off-diagonal entries give the responses to the other streams in the group. To restore the responses attained at $t_0$, we multiply the stored precoder on the right by a correction matrix $\mathbf X_g$ satisfying
\begin{equation}\label{eq:temporal-response-restoration}
\widetilde{\mathbf H}_g(t)\mathbf X_g=\widetilde{\mathbf H}_g(t_0).
\end{equation}

% 中文：一阶响应修正。
\begin{lemma}[First-Order Response Correction]\label{lem:temporal-response-correction}
% 中文：设 $\widetilde{\mathbf H}_g(t_0)$ 可逆。直接复用 $t_0$ 的预编码权值时，组内服务用户相对于 $t_0$ 的归一化响应误差为 $\boldsymbol\Delta_g\triangleq\widetilde{\mathbf H}_g(t_0)^{-1}\widetilde{\mathbf H}_g(t)-\mathbf I_{s_g}$。若 $\|\boldsymbol\Delta_g\|_2<1$，则恢复方程的唯一解及其一阶近似分别为
Assume $\widetilde{\mathbf H}_g(t_0)$ is nonsingular. Define $\boldsymbol\Delta_g\triangleq\widetilde{\mathbf H}_g(t_0)^{-1}\widetilde{\mathbf H}_g(t)-\mathbf I_{s_g}$. If $\|\boldsymbol\Delta_g\|_2<1$, the unique solution to \eqref{eq:temporal-response-restoration} and its first-order approximation are
\[
\mathbf X_g^\star=(\mathbf I_{s_g}+\boldsymbol\Delta_g)^{-1},
\qquad \mathbf X_g^{(1)}=\mathbf I_{s_g}-\boldsymbol\Delta_g.
\]
% 中文：一阶修正后的响应相对于目标响应 $\widetilde{\mathbf H}_g(t_0)$ 的归一化误差如下，其谱范数至多为 $\|\boldsymbol\Delta_g\|_2^2$。
After applying $\mathbf X_g^{(1)}$, the normalized error relative to the target response $\widetilde{\mathbf H}_g(t_0)$ is changed from $\boldsymbol\Delta_g$ to $\widetilde{\mathbf H}_g(t_0)^{-1}
\bigl(\widetilde{\mathbf H}_g(t)\mathbf X_g^{(1)}-\widetilde{\mathbf H}_g(t_0)\bigr)
=-\boldsymbol\Delta_g^2$.
\end{lemma}
\begin{proof}
% 中文：恢复方程等价于 $(\mathbf I_{s_g}+\boldsymbol\Delta_g)\mathbf X_g=\mathbf I_{s_g}$。当 $\|\boldsymbol\Delta_g\|_2<1$ 时，系数矩阵可逆，其逆矩阵的 Neumann 展开的前两项给出一阶修正。代入后得到下式，误差界由谱范数的次乘性得到。
\eqref{eq:temporal-response-restoration} is equivalent to $(\mathbf I_{s_g}+\boldsymbol\Delta_g)\mathbf X_g=\mathbf I_{s_g}$. Since $\|\boldsymbol\Delta_g\|_2<1$, the coefficient matrix is invertible, and the first two terms of the Neumann series for its inverse give $\mathbf X_g^{(1)}$. Substitution gives the normalized response error
$(\mathbf I_{s_g}+\boldsymbol\Delta_g)(\mathbf I_{s_g}-\boldsymbol\Delta_g)-\mathbf I_{s_g}=-\boldsymbol\Delta_g^2.$
\end{proof}
% 中文：在两次完整 L3 更新之间的修正时刻 $t$，由引理可得修正后的预编码矩阵
At a correction instant $t$ between full L3 updates, \lmref{lem:temporal-response-correction} gives the corrected precoder
\begin{equation}\label{eq:temporal-one-step}
\widetilde{\mathbf T}_g(t)=\widetilde{\mathbf T}_g(t_0)
 \bigl(2\mathbf I_{s_g}-\widetilde{\mathbf H}_g(t_0)^{-1}\widetilde{\mathbf H}_g(t)\bigr).
\end{equation}
% 中文：同一更新区间内的各次修正均复用上次完整 L3 更新时计算的 $\widetilde{\mathbf H}_g(t_0)^{-1}$。
All corrections within the same update interval reuse $\widetilde{\mathbf H}_g(t_0)^{-1}$, computed at the last full L3 update.

% 中文：动态LaMT更新算法。
\subsection{Dynamic LaMT Update Algorithm}\label{subsec:temporal-scheme}
\subsubsection{Layer Updates}
% 中文：算法 2 采用算法 1 的静态设计初始化。此后，L2 每隔 $\Delta_2$ 按当前波位方向更新合成矩阵 $\mathbf C(t)$，L3 每隔 $\Delta_3=m\Delta_2$ 按初始化时选定的 gZF 或 gRZF 规则重算各组预编码，其中 $m$ 为正整数。在两次完整 L3 更新之间，算法在 $t\in\mathcal T_{\rm c}$ 时按式（\ref{eq:temporal-one-step}）对上次完整更新得到的权值 $\widetilde{\mathbf T}_g(t_0)$ 进行响应修正，在其余跟踪时刻复用最近使用的未归一化权值。每次 L2 更新后，算法均根据当前合成波束重新归一化预编码列并分配流功率。
\algref{alg:temporal-layered} starts from the static design in \algref{alg:compact}. Every $\Delta_2$, L2 updates the synthesis matrix $\mathbf C(t)$ to track the current position directions. Every $\Delta_3=m\Delta_2$, with $m$ a positive integer, L3 recomputes each group precoder using the gZF or gRZF rule selected at initialization. Between full L3 updates, the algorithm applies the response correction in \eqref{eq:temporal-one-step} at each $t\in\mathcal T_{\rm c}$ to the weights $\widetilde{\mathbf T}_g(t_0)$ from the last full update. At the remaining tracking instants, it reuses the latest unnormalized weights. After every L2 update, the algorithm renormalizes the precoder columns and allocates stream power using the current synthesized beams.

\begin{algorithm}[!t]\normalcolor
\footnotesize
\renewcommand{\algorithmicrequire}{\textbf{Input:}}
\renewcommand{\algorithmicensure}{\textbf{Output:}}
% 中文：动态LaMT更新与发送。
\caption{Dynamic LaMT Update and Transmission}\label{alg:temporal-layered}
{
\begin{algorithmic}[1]
\setlength{\lamtalgwidth}{\linewidth}
% 中文：输入方向轨迹、总功率、设计与核参数、正则化参数、初始化时刻、两层更新周期、可选响应修正时刻及数据向量。
\REQUIRE User directions $\{\boldsymbol\theta_k(t)\}_{k\in{\mathcal K}}$ and position directions $\{\boldsymbol\theta_b(t)\}_{b\in\mathcal B}$, $P_{\rm T}$, $(l,s_{\max},h,\{b_g\})$, $\{\alpha_g(t)\}$, $t_{\rm init}$, $\Delta_2$, $\Delta_3=m\Delta_2$, $(M_x,M_y,\beta)$, response correction instants $\mathcal T_{\rm c}$ (empty for direct reuse), data vectors $\mathbf s$.
\ENSURE $\mathbf C(t)$, $\mathbf T(t)$, $\mathbf p(t)$, $\mathbf W(t)=\mathbf F\mathbf C(t)\mathbf T(t)$, and transmit vectors $\mathbf x$.
% 中文：第一层固定，初始化仅执行算法1的设计步骤，不调用其中的逐符号发送循环。
\lamtalgregionstart{lamtLoneAccent}{L1}
\item[] \lamtalgshade{lamtLone}{Fix $\mathbf F$ as in \algref{alg:compact}.}
\lamtalgregionend
% 中文：按算法1的设计步骤初始化分组、波位分配及预编码。
\STATE Set $t_0\leftarrow t_{\rm init}$. Execute {\algref{alg:compact}, Steps~\ref{ln:static-synthesis}--\ref{ln:static-assembly}} and retain $\{\mathcal U_g,\mathcal G_g,\mathcal I_g,\mathcal B_g,\widetilde{\mathbf T}_g\}$.
\STATE If $\mathcal T_{\rm c}\ne\varnothing$, store $\widetilde{\mathbf T}_g(t_0)$ and $\widetilde{\mathbf H}_g(t_0)^{-1}$ for each group.\label{ln:dynamic-reference}
% 中文：初始化后按计划时刻更新系数；逐符号发送独立使用最近更新的系数，分组和波位分配保持不变。
\item[] \textbf{Coefficient updates:}
\FOR{$t=t_{\rm init}+\Delta_2,t_{\rm init}+2\Delta_2,\ldots$}
% 中文：按当前波位方向，对各波位并行更新波束索引、合成系数和轴向波束，计算步骤见算法1。
\lamtalgregionstart{lamtLtwoAccent}{L2}
\STATE \lamtalgshade{lamtLtwo}{For all positions $b$ \textbf{in parallel}, update $\mathcal S_b$, $\mathbf c_b(t)$, and the axis beams from $\boldsymbol\theta_b(t)$ as in {\algref{alg:compact}, Steps~\ref{ln:static-support}--\ref{ln:static-axis-beams}}.}
\STATE \lamtalgshade{lamtLtwo}{$\mathbf C(t)=[\mathbf c_1(t),\ldots,\mathbf c_B(t)]$.}
\lamtalgregionend
\lamtalgregionstart{lamtLthreeAccent}{L3}
% 中文：核合成每次L2更新后均构造实际Gram矩阵，供归一化和适用时的L3重算共享。
\STATE \lamtalgshade{lamtLthree}{Form $\mathbf G_g$ by \eqref{eq:design-separable-matrices}, $\forall g$.}
\STATE \lamtalgshade{lamtLthree}{\algorithmicif\ $t\ge t_0+\Delta_3$ \algorithmicthen}
\begin{ALC@g}
\STATE \lamtalgshade{lamtLthree}{For all groups $g$ \textbf{in parallel}, form $\mathbf E_g(t)$ by \eqref{eq:design-separable-matrices} and recompute $\widetilde{\mathbf T}_g(t)$ as in {\algref{alg:compact}, Steps~\ref{ln:static-response-gram}--\ref{ln:static-weights}}.}
\STATE \lamtalgshade{lamtLthree}{Set $t_0\leftarrow t$ and repeat Step~\ref{ln:dynamic-reference}.}
\end{ALC@g}
% 中文：在指定跟踪时刻仅构造服务用户的响应，对最近一次完整设计的权值进行响应修正；其余时刻沿用最近使用的权值。
\STATE \lamtalgshade{lamtLthree}{\algorithmicelse\ \algorithmicif\ $t\in\mathcal T_{\rm c}$ \algorithmicthen}
\begin{ALC@g}
\STATE \lamtalgshade{lamtLthree}{For all groups $g$ \textbf{in parallel}, form only the served-user rows of $\mathbf E_g(t)$ and correct $\widetilde{\mathbf T}_g(t_0)$ by \eqref{eq:temporal-one-step}.}
\end{ALC@g}
\STATE \lamtalgshade{lamtLthree}{\algorithmicelse\ $\widetilde{\mathbf T}_g(t)\leftarrow\widetilde{\mathbf T}_g(t-\Delta_2),\ \forall g$.}
\STATE \lamtalgshade{lamtLthree}{\algorithmicendif}
% 中文：无论是否重算第三层，每次L2更新后均计算实际列能量和总能量，再归一化、分配功率并组装第三层矩阵。
\STATE \lamtalgshade{lamtLthree}{Update $\mathbf T(t)$ and $\mathbf p(t)$ as in {\algref{alg:compact}, Steps~\ref{ln:static-energy}--\ref{ln:static-assembly}}.}
\lamtalgregionend
\ENDFOR
% 中文：逐符号发送在整个传输期间执行，始终使用最近更新的一组C、T和p，而非等待更新循环结束。
\item[] \smash{\rlap{\rule[\dimexpr\baselineskip/2+\ht\strutbox/2-\dp\strutbox/2\relax]{\linewidth}{.3pt}}}\textbf{Per-symbol transmission:}
\STATE Throughout transmission, apply {\algref{alg:compact}, Steps~\ref{ln:static-symbol-start}--\ref{ln:static-symbol-end}} to each data vector $\bf s$ using the latest available $\mathbf C,\mathbf T,\mathbf p$ to obtain $\bf x$.
\end{algorithmic}
}
\end{algorithm}

% 中文：计算复杂度。
\subsubsection{Computational Cost}
% 中文：一次 L2 跟踪的开销 $C_{\rm track}$ 包括方向更新、波束合成，以及构造各组 $\mathbf G_g$ 用于归一化和功率分配。完整 L3 更新复用 $\mathbf G_g$，其额外开销 $C_{\rm prec}$ 来自构造各组响应矩阵 $\mathbf E_g$ 和重算组内预编码。各项矩阵运算的复杂度见第 \ref{subsubsec:spatial-cost} 节。
The cost $C_{\rm track}$ of one L2 tracking update includes updating directions, synthesizing beams, and forming and using each group matrix $\mathbf G_g$ for normalization and power allocation. A full L3 update reuses $\mathbf G_g$, so its additional cost $C_{\rm prec}$ comprises forming each response matrix $\mathbf E_g$ and recomputing the group precoder. Section~\ref{subsubsec:spatial-cost} gives the complexity of these matrix operations.
% 中文：每个 $\Delta_3=m\Delta_2$ 周期包含 $m$ 次 L2 跟踪和一次完整 L3 更新。固定分组与波位分配且直接复用权值时，不计初始化的单位时间平均更新开销为
Each interval $\Delta_3=m\Delta_2$ includes $m$ L2 tracking updates and one full L3 update. For fixed groups and position assignments with direct weight reuse, the average update cost per unit time, excluding initialization, is
\begin{equation}\label{eq:temporal-complete-cost}
\bar C_{\rm upd}=\frac{mC_{\rm track}+C_{\rm prec}}{\Delta_3}
=\frac{C_{\rm track}}{\Delta_2}+\frac{C_{\rm prec}}{\Delta_3}.
\end{equation}
% 中文：在相同的 L2 跟踪周期下，单位时间内的完整 L3 重算开销降至每次跟踪均重算时的 $1/m$。启用响应修正时，还需计入每次完整 L3 更新时对 $\widetilde{\mathbf H}_g(t_0)$ 求逆的开销，以及各修正时刻的响应修正开销。初始化沿用算法 \ref{alg:compact}，逐符号复杂度见式（\ref{eq:symbol-processing-cost}）。
For the same L2 tracking period, the full L3 recomputation cost per unit time is $1/m$ of that incurred by recomputing at every tracking update. Enabling response correction adds the cost of inverting $\widetilde{\mathbf H}_g(t_0)$ for each group at each full L3 update and applying the correction at each $t\in\mathcal T_{\rm c}$. Initialization follows \algref{alg:compact}, and per-symbol complexity is given by \eqref{eq:symbol-processing-cost}.
\label{compact:temporal-end}

% 中文：硬件实现考虑。
\section[Hardware Implementation]{{Hardware Implementation Discussion}}\label{sec:hardware}

% 中文：在本文的架构中，所有波位共享一次二维IFFT，并由 \(\mathbf D\) 完成逐阵元幅度加权。这一共享变换可借鉴已有卫星波束成形器在现场可编程门阵列上采用的并行二维 FFT 架构。不同 FFT 实现的逻辑资源需求与估算功耗有所不同。另一种实现是在数字基带保留 L2 和 L3，由射频馈电网络实现 L1。在这种实现中，每个输入端口对应一个码本波束，网络按 \(\mathbf F\) 相应列规定的幅度和相位向各阵元馈电。标准 DFT 码本可由耦合器和固定移相器构成的 Butler 网络实现，过采样码本则要求网络能够同时形成细网格上的所选波束，并提供 \(\mathbf D\) 规定的幅度加权。时刻 \(t\) 的活跃地面波位集合记为 \(\mathcal B_{\rm act}(t)\)，该集合可随业务需求变化。由于波位 \(b\) 选用的码本波束由 \(\mathcal S_b(t)\) 索引，开关网络只需将射频链接至并集 \(\bigcup_{b\in\mathcal B_{\rm act}(t)}\mathcal S_b(t)\) 中的端口。若每个所选端口由一条射频链驱动，且 \(\max_t\bigl|\bigcup_{b\in\mathcal B_{\rm act}(t)}\mathcal S_b(t)\bigr|<N\)，则可用少于 \(N\) 条射频链驱动完整阵列。
{In the proposed architecture, all positions share a single two-dimensional IFFT, followed by elementwise amplitude weighting by $\mathbf D$. The shared transform could draw on the parallel two-dimensional FFT architecture implemented on a field-programmable gate array for satellite beamforming~\cite{Garces2025ParallelFFT}. Logic resource requirements and estimated power consumption vary across FFT implementations~\cite{Palisetty2022FFT}. Alternatively, L1 could use an RF feed network while L2 and L3 remain in digital baseband. Each input port would correspond to one codebook beam, and the network would feed the array elements with the amplitudes and phases specified by the corresponding column of $\mathbf F$. A Butler network of couplers and fixed phase shifters can implement a standard DFT codebook~\cite{Fonseca2015Networks}. An oversampled codebook requires the network to form the selected beams on the finer grid simultaneously and provide the amplitude weighting specified by $\mathbf D$. The set of active ground positions at time $t$, denoted by $\mathcal B_{\rm act}(t)$, can vary with traffic demand. Since $\mathcal S_b(t)$ indexes the codebook beams selected for position $b$, a switch network need only connect the RF chains to the ports in $\bigcup_{b\in\mathcal B_{\rm act}(t)}\mathcal S_b(t)$. If one RF chain drives each selected port and $\max_t\bigl|\bigcup_{b\in\mathcal B_{\rm act}(t)}\mathcal S_b(t)\bigr|<N$, fewer than $N$ RF chains suffice to drive the full array.}
% 中文：在星上数字基带实现中，L2 需存储所选码本波束的索引和合成系数，L3 则按组存储预编码权值。为在权值更新期间维持连续传输，处理器可从当前缓冲区读取逐符号处理所需的参数，同时将更新后的参数写入另一缓冲区，并在预定的符号边界切换。
{For the digital baseband implementation, L2 stores the indices and synthesis coefficients of the selected codebook beams, and L3 stores the precoding weights for each group. To maintain continuous transmission during weight updates, the processor can read the parameters for per-symbol processing from the active buffer while writing the updated parameters to a second buffer, then switch buffers at a designated symbol boundary.}

\section{Numerical Results}\label{sec:results}

\subsection{Simulation Setup}\label{subsec:sim-setup}
% 中文：仿真考虑低轨卫星下行传输。卫星沿圆形赤道轨道运行，其指向星下点的阵列将波束指向预设地面波位。仿真参数如表所示。两种分组配置用于评估和频谱效率与计算开销之间的权衡。总发射功率 \(P_{\rm T}\) 和等效噪声带宽均对应同一时频资源。各套用户布局共用一组预设地面波位。我们在初始仰角不低于 \(30^\circ\) 的覆盖范围内随机选取波位方向，要求任意两个方向至少相隔一个 DFT 网格间距，再由这些方向确定地面波位。为评估千波束传输，我们设置 1,024 个预设地面波位，并在每个波位附近同时服务一名用户。在 $t_0$ 时刻，从卫星看，用户相对其波位在两个轴上的方向余弦偏移相互独立，均服从 $[-a,a]$ 上的均匀分布，单位为标准 DFT 网格间距。卫星运动期间，用户的地面位置保持固定。所报告的和频谱效率均对信道衰落和用户布局取平均。在比较动态更新开销或考察更新周期对性能的影响时，进一步对观察区间内的和频谱效率取时间平均。在下文的对比方案中，gZF 和 gRZF 分别表示分组迫零预编码和分组正则化迫零预编码，后缀 RC 表示启用式 \eqref{eq:temporal-one-step} 中的响应修正。
We consider the downlink of an LEO satellite in a circular equatorial orbit. Its nadir-facing array steers beams toward the prescribed ground positions. 
The simulation parameters are listed in Table~\ref{tab:simulation-parameters}. The two grouping configurations assess the tradeoff between sum SE and computational cost.
The total transmit power $P_{\rm T}$ and the equivalent noise bandwidth refer to the same time-frequency resource.
All user layouts share one set of prescribed ground positions. To obtain these positions, we randomly sample directions within the initial coverage region, subject to a minimum elevation angle of $30^\circ$ and a minimum pairwise separation of one DFT grid spacing, and map them to the ground. 
{To evaluate TBLEO transmission, we consider 1,024 prescribed ground positions and simultaneously serve one user near each position.} At $t_0$, the offsets between the user and its assigned position in the two direction cosines are independent and uniformly distributed over $[-a,a]$, in units of the standard DFT grid spacing. The set of users served simultaneously can be optimized by user scheduling~\cite{Wu2023Scheduling}.
{We average the sum SE over fading and user layouts. For the update-cost comparison and the update-period scan, we also average over the observation interval.}
% 中文：前缀 AD 和 BS 分别表示阵元域预编码和波束域预编码。
{The prefixes \textbf{AD} and \textbf{BS} denote antenna-domain and beamspace precoding, respectively.}
In the schemes below, \textbf{gZF} and \textbf{gRZF} denote groupwise ZF and groupwise RZF, respectively. The suffix \textbf{RC} indicates that the response correction in~\eqref{eq:temporal-one-step} is enabled.
% 中文：主性能比较的仿真参数；配置1/2的数值按斜线顺序列出，主性能比较采用物理链路功率。
\begin{table}[!t]
\centering
% 参数来源：3GPP TR 38.821 的表 6.1.1.1-1 和表 6.1.1.1-3 给出轨道、载频及手持终端参数。Li 等图 2(a) 给出满阵参考尺寸，You 等第 II-A 节给出双轴半波长间距。
\caption{{Main Simulation Parameters}}
\label{tab:simulation-parameters}
\begin{tabular}{@{}>{\raggedright\arraybackslash}p{0.49\columnwidth}@{\hspace{0.7em}}l@{}}
\toprule
\textbf{Parameter} & \textbf{Value}\\
\midrule
Satellite altitude~{\cite{TR38821}} & 600 km\\
Transmit array size~{\cite{Hayashi2025Array,Li2025Thinned}} & $N_x\times N_y=64\times64$\\
Antenna spacing~{\cite{You2020LEO}} & $d_x=d_y=\lambda/2$\\
Carrier frequency~{\cite{TR38821}} & 2 GHz\\
Number of users / positions & $K=B=1024$\\
Rician factor & $\kappa_k=20$~dB\\
Transmit element gain~{\cite{Li2022Downlink}} & 6 dBi\\
Receive antenna gain~{\cite{TR38821}} & 0 dBi\\
Total transmit power per resource & $P_{\rm T}=35$~dBm\\
% 参数依据：TR 38.821 表 6.1.2-4 给出 S-band 的 30 kHz 子载波间隔，本文取其作为所分析资源的等效噪声带宽。
Equivalent noise bandwidth~{\cite{TR38821}} & 30 kHz\\
Receiver noise figure~{\cite{TR38821}} & 7 dB\\
Receive antenna temperature~{\cite{TR38821}} & 290 K\\
User offset along each axis & $\mathcal U[-0.15,0.15]$ DFT spacings\\
Monte Carlo user layouts & 50\\
\midrule
Served users per group (Configs.~1/2) & $s_g\le s_{\max}=32$ / $64$\\
Protected users per group & $h=16$ / $64$\\
Assigned positions per group & $b_g=56$ / $136$\\
Kernel grid / window width & $M_x=M_y=78,\quad l=3$\\
Kernel shape parameter & $\beta=4.85$\\
% 中文：图中投影合成每个波位使用 5×5 窗口，共 25 个 DFT 波束。
{Projection-based synthesis window} & {$5\times5$ (25 beams)}\\
DFT beams per BS-gZF/gRZF group & 81 / 161\\
% REVIEW gamma-t 2: 正则化因子采用当前预编码设计时刻的平均信道功率。
RZF regularization & $\alpha_g(t)=K^2\sigma^2/(P_{\rm T}\sum_{k=1}^{K}\gamma_k(t))$\\
\bottomrule
\end{tabular}
\end{table}

\begin{itemize}
% 中文：AD-ZF/RZF在阵元域为全部用户联合设计ZF/RZF预编码。
\item \textbf{AD-ZF/RZF}: Joint ZF/RZF precoding for all users in the antenna domain~\cite{Peel2005Inversion,Wagner2012RZF}.
% 中文：BS-ZF/RZF采用文献Wang2026Multistream中的用户中心方法选择K个不同的DFT波束，并在文献Ha2022JointDFT的波束域结构下进行联合ZF/RZF预编码。
\item \textbf{BS-ZF/RZF}: Joint ZF/RZF precoding over $K$ DFT beams selected by the user-centric method in~\cite{Wang2026Multistream}, using the beamspace structure of~\cite{Ha2022JointDFT}.
% 中文：分组BS设计沿用LaMT的服务与保护用户集合，通过以用户为中心的DFT选束直接组合表中给定数量的DFT波束。
\item \textbf{BS-gZF/gRZF}: The designs in \eqref{eq:local-zf-design} and \eqref{eq:local-rzf-design} with $\mathbf G_g=\mathbf I$, using user-centric DFT beam selection and the same served and protected user sets as LaMT. The number of selected DFT beams per group is specified in Table~\ref{tab:simulation-parameters}.
% 中文：LaMT-gZF-Static采用算法1，按指定周期重算发射权值，并在更新之间保持不变。
\item \textbf{LaMT-gZF/gRZF-Static}: \algref{alg:compact}, with transmit weights recomputed at the specified period and held between updates.
% 中文：LaMT-gZF-Dynamic采用算法2。图例前两个数值分别表示L2跟踪周期与L3重算周期，带RC的方案还给出响应修正周期。
\item \textbf{LaMT-gZF/gRZF-Dynamic (-RC)}: \algref{alg:temporal-layered}. In the figure legends, the first two values give the L2 tracking period and the L3 recomputation period, respectively. For schemes with RC, the third value gives the response correction period.
\end{itemize}
% 中文：AD 和 BS 基线根据用户方向确定阵列响应并设计预编码。LaMT 在 L2 朝预设地面波位合成波束，在 L3 根据各用户对这些波束的响应设计分组预编码。
The AD and BS baselines design their precoders using array responses at the user directions. LaMT synthesizes beams toward the prescribed ground positions in L2 and uses the user responses to these beams for groupwise precoding in L3.
We express multiplication costs in equivalent complex multiplications, with four real multiplications counted as one complex multiplication.
% 中文：我们在配备四颗 Intel Xeon Gold 6154 处理器的服务器上使用 Python 3.10.11 测量运行时间，每次计时均将矩阵运算库的线程数上限设为 4。累计更新时间包括初始预编码设计以及观察区间内后续各次更新的耗时。
{We measure runtimes in Python 3.10.11 on a server with four Intel Xeon Gold 6154 processors, limiting the linear algebra libraries to four threads per run. The cumulative update time includes the initial precoder design and all subsequent updates over the observation interval.}

\subsection{Spatial Performance and Design Tradeoffs}\label{subsec:sim-spatial}\label{subsec:sim-complexity}\label{subsec:sim-bounds}
\begin{figure}[!t]
\setlength{\abovecaptionskip}{4pt}
\centering
\includegraphics[width=0.94\columnwidth]{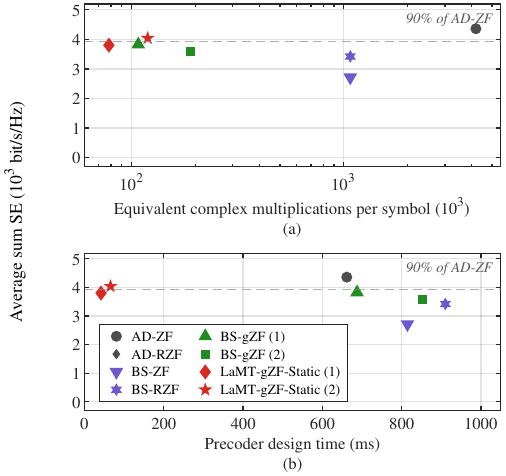}
\vspace{-2mm}
% 中文：平均和频谱效率与(a)每符号等效复乘开销估计、(b)预编码设计时间。
\caption{Average {sum SE} versus (a) equivalent complex multiplications per symbol and (b) precoder design time.}\label{fig:results-performance}
\vspace{-5mm}
\end{figure}

\begin{figure}[!t]
\setlength{\abovecaptionskip}{4pt}
\centering
\makebox[\columnwidth][c]{\includegraphics[width=0.49\textwidth]{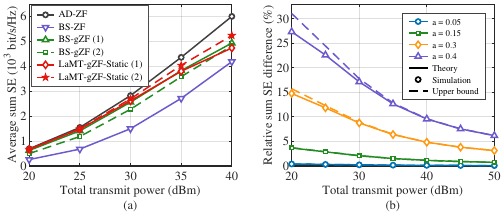}}
% 中文：ZF传输随总发射功率变化的(a)平均和频谱效率，以及(b)精确波位波束合成相对AD-ZF的和频谱效率差。
\caption{ZF transmission versus total transmit power: (a) average {sum SE} and (b) {relative difference in sum SE} between exact position-beam synthesis and AD-ZF.}\label{fig:static-power}\label{fig:spatial-rate-validation}
\vspace{-5mm}
\end{figure}

% 中文：两幅图比较各静态方案的平均和频谱效率、计算开销，以及不同总发射功率下的性能。LaMT-gZF-Static配置(2)以AD-ZF的2.84%的逐符号等效复乘次数和9.91%的预编码设计时间，达到其92.6%的平均和频谱效率。配置(1)和(2)展示了平均和频谱效率与计算开销之间的权衡。波束域方案同样降低了逐符号处理开销，但针对用户评估和选择DFT波束增加了实测设计时间。图(a)进一步表明，在整个测试功率范围内，LaMT-gZF-Static配置(2)的平均和频谱效率均高于BS-gZF配置(2)。
{Figs.~\ref{fig:results-performance} and~\ref{fig:static-power}(a) compare the static schemes in terms of average sum SE, computational cost, and performance across total transmit powers. LaMT-gZF-Static (2) achieves 92.6\% of the AD-ZF average sum SE using 2.84\% of its per-symbol equivalent complex multiplications and 9.91\% of its precoder design time. Configurations~(1) and (2) illustrate the tradeoff between average sum SE and computational cost. The beamspace schemes also reduce per-symbol processing, but evaluating and selecting DFT beams for the users adds to their measured design time. Fig.~\ref{fig:static-power}(a) further shows that LaMT-gZF-Static (2) achieves higher average sum SE than BS-gZF (2) throughout the considered power range.}

\begin{figure}[!t]
\setlength{\abovecaptionskip}{4pt}
\centering\includegraphics[width=0.84\columnwidth]{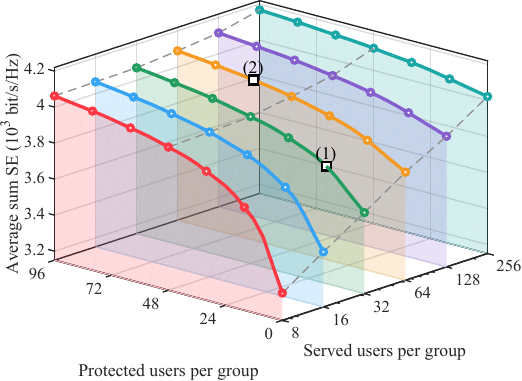}
% 中文：35dBm下平均和频谱效率随每组服务用户数和保护用户数的变化。
\caption{Average {sum SE} versus the numbers of served and protected users per group at 35 dBm.}\label{fig:results-mechanisms}
\vspace{-5mm}
\end{figure}

% 中文：图(b)比较精确波位波束合成与AD-ZF。标记点表示仿真结果，实线和虚线分别表示命题position-loss中的理论表达式position-zf-exact-loss和上界position-zf-loss-bound，二者均以AD-ZF的平均和频谱效率归一化。标记点与实线吻合，验证了理论表达式。即使采用精确合成，用户偏移范围越大，相对损失也越大。提高总发射功率可减小该相对损失，并使上界更紧。
{Fig.~\ref{fig:spatial-rate-validation}(b) compares exact position-beam synthesis with AD-ZF. Markers show simulation results, while solid and dashed lines show the theoretical expression \eqref{eq:position-zf-exact-loss} and upper bound \eqref{eq:position-zf-loss-bound} from \ppnref{prop:position-loss}, respectively, normalized by the average sum SE of AD-ZF. The agreement between the markers and solid lines validates the expression. Even with exact synthesis, the relative loss increases as the user-offset range widens. Increasing total transmit power reduces this relative loss and tightens the upper bound.}
% 中文：图7表明，保护用户较少时，增大服务组可显著提高和频谱效率。本实验取 $b_g=k_g+8$，因此每增加一名保护用户，组内也相应多分配一个波位波束。利用这些波束抑制对更多组外用户的干扰，可缩小小组与大组之间的和频谱效率差距，代价是组内预编码矩阵变大。
\figref{fig:results-mechanisms} shows that larger served groups achieve substantially higher {sum SE} when few users are protected. In this experiment, we set $b_g=k_g+8$, so protecting more users also provides more position beams. Using these beams to suppress interference at more out-of-group users narrows {the gap in sum SE between} small and large groups at the cost of larger groupwise precoding matrices.

\vspace{-3mm}
\subsection{Temporal Performance and Layer Updates}\label{subsec:sim-temporal}
\begin{figure}[!t]
\setlength{\abovecaptionskip}{4pt}
\centering
\includegraphics[width=0.98\columnwidth]{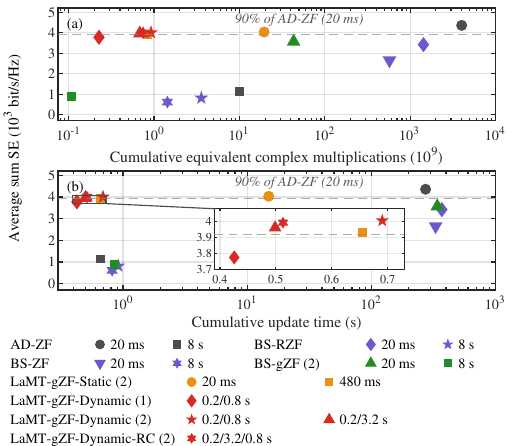}
% 中文：8 s内平均和频谱效率与累计更新等效复乘次数、累计更新时间。对于静态 LaMT 及 AD、BS 基线方案，图中所列周期表示发射权值的重算间隔。
\caption{Average {sum SE} versus (a) cumulative equivalent complex multiplications for updates and (b) cumulative update time over 8~s. {For static LaMT and the AD and BS baselines, each listed period specifies how often the transmit weights are recomputed.}}\label{fig:results-temporal-products}
\vspace{-4mm}
\end{figure}
% 中文：图8表明，动态LaMT通过L2跟踪波位方向，并在跟踪期间复用L3分组预编码权值，以较低的更新开销保持较高的平均和频谱效率。LaMT-gZF-Dynamic配置2每0.2 s进行L2跟踪、每0.8 s重算L3，达到每20 ms重算预编码的AD-ZF基线92.0%的平均和频谱效率，累计更新等效复乘次数和累计更新时间分别仅为该基线的0.023%和0.253%。保持 L2 跟踪周期不变，将 L3 重算周期从 0.8 s 延长至 3.2 s 会降低平均和频谱效率。每 0.8 s 对复用权值进行一次响应修正，可挽回约 72% 的上述和频谱效率损失，相比同一重算周期下直接复用权值，累计更新时间仅增加 2.85%。
Fig.~\ref{fig:results-temporal-products} shows that dynamic LaMT sustains a high average {sum SE} at low update cost by tracking Earth-fixed positions in L2 while reusing the L3 groupwise precoding weights. With L2 tracking every 0.2~s and L3 recomputation every 0.8~s, LaMT-gZF-Dynamic (2) achieves 92.0\% of the average {sum SE} of AD-ZF with 20-ms updates, using only 0.023\% of its cumulative equivalent complex multiplications for updates and 0.253\% of its cumulative update time. With the L2 tracking period fixed, extending the L3 recomputation period from 0.8 to 3.2~s reduces the average {sum SE}. Correcting the reused weights every 0.8~s recovers about 72\% of this loss and increases cumulative update time by only 2.85\% relative to direct reuse at the same 3.2-s period.

\begin{figure}[!t]
\setlength{\abovecaptionskip}{4pt}
\centering
\includegraphics[width=\columnwidth]{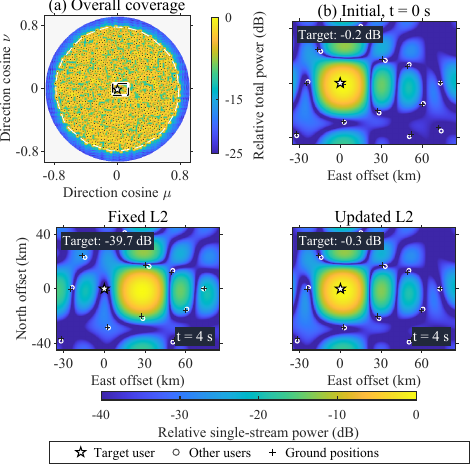}
% 中文：发射方向图：(a)1024个数据流的初始覆盖，白线标出预设地面波位所在的区域；(b)一个选定用户的初始发射方向图。下排比较复用初始L3预编码时固定与更新L2的方向图。总发射方向图与单用户发射方向图分别以各自初始峰值归一化。
\caption{Transmit patterns: (a) initial coverage with 1024 streams, {with the region containing the prescribed ground positions outlined in white}; (b) {initial transmit pattern for one selected user}. The lower row compares fixed and updated L2 while reusing the initial L3 precoder. {The total and per-user transmit patterns} use their respective initial peak references.}\label{fig:beam-energy-tracking}
\vspace{-6mm}
\end{figure}

\begin{figure*}[!t]
\centering
\begin{minipage}[t]{0.32\textwidth}\vspace{0pt}
\setlength{\abovecaptionskip}{4pt}
\centering
\includegraphics[width=\linewidth]{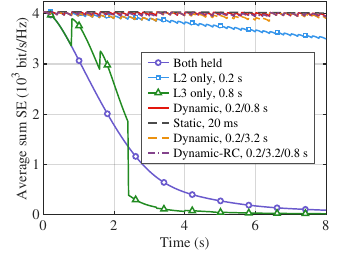}
% 中文：LaMT-gZF配置2在35 dBm下不同更新策略的平均和频谱效率。周期顺序同图results-temporal-products。
\caption{Average {sum SE} for LaMT-gZF (2) under different update policies at 35 dBm.}\label{fig:dynamic-ablation}
\end{minipage}\hfill
\begin{minipage}[t]{0.32\textwidth}\vspace{0pt}
\setlength{\abovecaptionskip}{4pt}
\centering
\includegraphics[width=\linewidth]{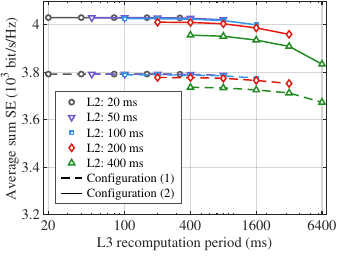}
% 中文：35dBm下不同L2跟踪周期对应的平均和频谱效率随L3重算周期的变化。
\caption{Average {sum SE} versus L3 recomputation period for different L2 tracking periods at 35 dBm.}\label{fig:dynamic-period-scan}
\end{minipage}\hfill
\begin{minipage}[t]{0.32\textwidth}\vspace{0pt}
\setlength{\abovecaptionskip}{4pt}
\centering
\includegraphics[width=\linewidth]{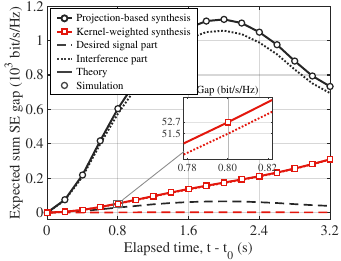}
% 中文：L2跟踪后，重算与复用联合ZF之间的期望和频谱效率差。
\caption{{Gap in expected sum SE} between recomputed and reused joint ZF after L2 tracking.}\label{fig:temporal-reuse-validation}
\end{minipage}
\vspace{-5mm}
\end{figure*}

% 中文：图9展示了LaMT的千波束覆盖。在复用初始L3预编码权值时，固定L2会使选定用户发射方向图的主瓣随卫星运动逐渐偏离目标用户，而更新L2可使主瓣保持在目标附近。图10进一步表明，固定L2时，即使重算L3，和频谱效率仍随卫星运动下降。采用L2跟踪后，每0.8 s重算L3可使时间平均和频谱效率较仅跟踪L2提高5.4%。当L3重算周期延长至3.2 s时，在两次重算之间修正权值也能弥补部分和频谱效率损失。图11进一步显示，在所测试的配置下，固定L3重算周期并缩短L2跟踪间隔可提高平均和频谱效率，而在相同的L2跟踪周期下，延长L3权值的复用时间则会降低平均和频谱效率。
Fig.~\ref{fig:beam-energy-tracking} illustrates the thousand-beam coverage of LaMT. With the initial L3 precoding weights held fixed, the main lobe of {the transmit pattern of the selected user} drifts away from the target user as the satellite moves if L2 is fixed. Updating L2 keeps the main lobe near the target.
Fig.~\ref{fig:dynamic-ablation} shows that with L2 fixed, the {sum SE} declines as the satellite moves even when L3 is recomputed. With L2 tracking, recomputing L3 every 0.8~s increases the time-averaged {sum SE} by 5.4\% over L2 tracking alone. When the L3 recomputation period is extended to 3.2~s, correcting the weights between recomputations recovers {part of the loss}. In the configurations tested in Fig.~\ref{fig:dynamic-period-scan}, shortening the L2 tracking interval at a fixed L3 recomputation period increases the average {sum SE}, whereas extending L3 weight reuse at a fixed L2 interval reduces it.

% 中文：图12比较了在相同的当前L2波束上重算联合ZF权值与复用初始L3权值所得的期望和频谱效率。每次L2跟踪更新时，投影合成都以标准64×64 DFT网格上最接近当前波位方向的网格点为中心选取5×5窗口。对于两种合成方法，命题2预测的和频谱效率差均与直接计算结果吻合。复用0.8 s后，投影合成与核加权合成的和频谱效率差分别为604和52.7 bit/s/Hz，其中残余用户间干扰的贡献均超过95%。在这两组配置下，核加权合成能更好地保持原L3权值的干扰抑制能力。
Fig.~\ref{fig:temporal-reuse-validation} compares the expected {sum SE values} obtained by recomputing joint ZF on the current L2 beams and by reusing the initial L3 weights on those same beams. At each L2 tracking update, projection-based synthesis centers its $5\times5$ window on the point of the standard $64\times64$ DFT grid nearest to the current position direction. For both synthesis methods, {the gap in sum SE} predicted by \ppnref{prop:temporal-gain-and-cancellation} agrees with direct evaluation. After 0.8~s of reuse, the gap is 604~bit/s/Hz for projection-based synthesis and 52.7~bit/s/Hz for kernel-weighted synthesis. Residual interuser interference accounts for more than 95\% of each gap. Under these configurations, kernel-weighted synthesis better preserves interference suppression by the reused L3 weights.

\vspace{-3mm}
\section{Conclusion}\label{sec:conclusion}
\vspace{-1mm}
% 中文：本文提出了面向 TBLEO 系统的分层多波束传输（LaMT）架构。
% LaMT 通过分层架构与多时间尺度更新组织空间处理和权值更新，并通过稀疏处理及各层的高效实现，降低千波束并发传输的计算开销。
% 我们从空间与时间两个维度建立了性能分析理论，揭示波位合成与预编码复用对传输性能的影响，并据此提出了各层在空间和时间上的新设计并构建低复杂度静态与动态算法。仿真结果表明，LaMT在保持较高和频谱效率的同时显著降低逐符号处理与动态更新开销，为大规模并发波束的TBLEO传输提供了有效的架构支撑。
{This paper proposed the LaMT architecture for TBLEO systems. LaMT organizes spatial processing and weight updates through a layered architecture and multi-timescale updates, while sparse processing and efficient implementation of each layer reduce the computational cost of thousand-beam concurrent transmission.} We established a theory for analyzing spatial and temporal performance that reveals how position-beam synthesis and precoder reuse affect transmission performance. Furthermore, we proposed new spatial and temporal designs for the LaMT layers and developed static and dynamic algorithms. Simulations demonstrated that LaMT substantially reduces per-symbol processing and dynamic update costs while maintaining high {sum SE}, providing an effective architecture for TBLEO transmission with large numbers of concurrent beams.

\label{compact:body-end}
\appendices
% 中文：空间和频谱效率差命题的证明。
\begingroup
\vspace{-3mm}
\section{Proof of Proposition~\ref{prop:position-loss}}\label{app:compact-position}
% 中文：令P_i=B_i B_i^dagger为到B_i列空间的正交投影矩阵。由式position-joint-zf及P_i^H P_i=P_i，有
Let $\mathbf P_i=\mathbf B_i\mathbf B_i^\dagger$ be the orthogonal projector onto $\range(\mathbf B_i)$. Equation~\eqref{eq:position-joint-zf} and $\mathbf P_i^H\mathbf P_i=\mathbf P_i$ give
\begin{align}
\mathbf V\mathbf B_i\widetilde{\mathbf T}_i
&=\mathbf V\mathbf P_i\mathbf V^H\mathbf J_i^{-1}=\mathbf I_K,\notag\\
(\mathbf B_i\widetilde{\mathbf T}_i)^H\mathbf B_i\widetilde{\mathbf T}_i
&=\mathbf J_i^{-1}\mathbf V\mathbf P_i\mathbf V^H\mathbf J_i^{-1}
=\mathbf J_i^{-1}.
\end{align}
% 中文：取迹得Q_i=tr(J_i^{-1})。由两种设计的SNR关系可得下式。对其两侧取以2为底的负对数，再对衰落取期望并对用户求和，即得精确和频谱效率差。
Taking the trace gives $Q_i=\operatorname{tr}(\mathbf J_i^{-1})$. Since $\gamma_{i,k}=(1-\delta_{r,i})\gamma_{r,k}$, we have $\frac{1+\gamma_{i,k}}{1+\gamma_{r,k}}
=1-\delta_{r,i}\frac{\gamma_{r,k}}{1+\gamma_{r,k}}$.
Applying $-\log_2(\cdot)$ to both sides, taking expectations over fading, and summing over users gives \eqref{eq:position-zf-exact-loss}.
% 中文：令Z_k=gamma_r,k/(1+gamma_r,k)，则其期望为psi_r,k。对于任意delta_ri<1，函数f(z)=-log2(1-delta_ri z)在[0,1]上为凸函数。Jensen不等式给出下界。由凸性及f(0)=0，有f(z)<=z f(1)。取z=Z_k并求期望，得到
Let $Z_k=\gamma_{r,k}/(1+\gamma_{r,k})$, so that $\E_{g_k}\{Z_k\}=\psi_{r,k}$. For every $\delta_{r,i}<1$, the function $f(z)=-\log_2(1-\delta_{r,i}z)$ is convex on $[0,1]$, so Jensen's inequality gives the lower bound. Convexity and $f(0)=0$ also give $f(z)\le zf(1)$. Setting $z=Z_k$ and taking expectations yields
\begin{equation}
f(\psi_{r,k})\le\E_{g_k}\{f(Z_k)\}\le\psi_{r,k}f(1).
\end{equation}
% 中文：逐用户求和即得式position-zf-loss-bound，包括delta_ri为负的情况。P_T=0时，和频谱效率差及其上下界均为零。固定空间设计，若gamma_r,k几乎处处趋于无穷，则Z_k几乎处处趋于1。由于0<=Z_k<=1，由支配收敛定理得psi_r,k趋于1。该用户的上下界因而趋于同一个值f(1)=-log2(1-delta_ri)，其频谱效率差也趋于该值。
Summing over users proves \eqref{eq:position-zf-loss-bound}, including negative $\delta_{r,i}$. For $P_{\rm T}=0$, {the difference in sum SE and both bounds} are zero. For fixed spatial designs, $\gamma_{r,k}\to\infty$ almost surely implies $Z_k\to1$ almost surely. Since $0\le Z_k\le1$, dominated convergence gives $\psi_{r,k}\to1$. Both bounds for user $k$ therefore converge to $f(1)=-\log_2(1-\delta_{r,i})$, as does {the difference in SE for that user}.
% 中文：由0<=P_i<=I_N，有J_i<=V V^H=J_ant。因此J_i^{-1}>=J_ant^{-1}，取迹得Q_i>=Q_ant，故delta_ant,i>=0。当P_i V^H=V^H时，有J_i=J_ant及Q_i=Q_ant，和频谱效率差为零。证毕。
Finally, $\mathbf0\preceq\mathbf P_i\preceq\mathbf I_N$ gives $\mathbf J_i\preceq\mathbf V\mathbf V^H=\mathbf J_{\rm ant}$. Thus, $\mathbf J_i^{-1}\succeq\mathbf J_{\rm ant}^{-1}$, implying $Q_i\ge Q_{\rm ant}$ and $\delta_{\mathrm{ant},i}\ge0$. If $\mathbf P_i\mathbf V^H=\mathbf V^H$, then $\mathbf J_i=\mathbf J_{\rm ant}$ and $Q_i=Q_{\rm ant}$, so {the difference in sum SE is zero}. This completes the proof.
\par

\endgroup

\bibliographystyle{IEEEtran}
\bibliography{references}
\end{document}